\pdfoutput=1
\documentclass[letterpaper,twocolumn,10pt]{article}
\usepackage[letterpaper,textwidth=7in,textheight=9in,top=1in,columnsep=0.33in,centering]{geometry}
\usepackage[T1]{fontenc}
\usepackage{newtxtext,newtxmath}
\usepackage{iftex}
\ifPDFTeX   
  \usepackage{newunicodechar}
  \newunicodechar{λ}{\ensuremath{\lambda}}\newunicodechar{Λ}{\ensuremath{\Lambda}}\newunicodechar{≥}{\ensuremath{\geq}}
  \newunicodechar{≤}{\ensuremath{\leq}}\newunicodechar{≈}{\ensuremath{\approx}}\newunicodechar{−}{\ensuremath{-}}
\fi
\usepackage{graphicx,longtable,booktabs,array,calc,amsmath}
\usepackage{xurl}
\usepackage{placeins}
\usepackage{totpages}
\usepackage[round,authoryear]{natbib}
\usepackage[hidelinks]{hyperref}
\usepackage[compact]{titlesec}
\titleformat{\section}{\large\bfseries}{}{0pt}{}
\titleformat{\subsection}{\normalsize\bfseries}{}{0pt}{}
\titleformat{\subsubsection}[runin]{\normalsize\bfseries}{}{0pt}{}[.]
\titlespacing*{\section}{0pt}{1.6ex plus .5ex minus .2ex}{1ex plus .2ex}
\titlespacing*{\subsection}{0pt}{1.4ex plus .5ex minus .2ex}{.8ex plus .2ex}
\titlespacing*{\subsubsection}{0pt}{1ex plus .3ex}{.5em}
\renewenvironment{abstract}{\section*{\centering Abstract}}{\par}

\makeatletter
\DeclareRobustCommand{\textsubscript}[1]{\@textsubscript{\selectfont#1}}   
\DeclareRobustCommand{\textsuperscript}[1]{\@textsuperscript{\selectfont#1}}
\makeatother
\providecommand{\tightlist}{\setlength{\itemsep}{0pt}\setlength{\parskip}{0pt}}
\makeatletter
\def\maxwidth{\ifdim\Gin@nat@width>\linewidth\linewidth\else\Gin@nat@width\fi}
\def\maxheight{\ifdim\Gin@nat@height>\textheight\textheight\else\Gin@nat@height\fi}
\makeatother
\setkeys{Gin}{width=\maxwidth,height=\maxheight,keepaspectratio}
\providecommand{\pandocbounded}[1]{#1}
\hypersetup{pdftitle={Short Prompts, Still Trapped: A Metastable Prefix-Cache Failure in vLLM},pdfauthor={Nurmukhammed Kalmamatov and Munara Tolubaeva}}
\begin{document}
\twocolumn[{\centering
{\Large\bfseries Short Prompts, Still Trapped: A Metastable Prefix-Cache Failure in vLLM\par}
\vspace{1.6em}
{\large Nurmukhammed Kalmamatov\qquad Munara Tolubaeva\par}
\vspace{.5em}
Salymbekov University, Kyrgyzstan\par
\vspace{.3em}
\texttt{nurmuhammed@salymbekov.com}\qquad \texttt{munara.tolubaeva@salymbekov.com}\par

\vspace{2em}}]
\begin{abstract}
AI agents resend their growing conversation on every turn, so serving engines cache the computed state of earlier turns. Recent preprints describe a metastable failure: a short burst pushes that state out of the cache, and the engine stays slow and without its cache long afterwards, at a load it handled before. In those reports, prompts grew past 10 thousand tokens. Most tested loads at least 1.35 times what the engine serves without its cache, by our estimate; one later report lost the cache at 1.25 times, beside controls that kept it, and at 1.15 times, in a test without such controls. We find the failure with prompts of 2 to 4 thousand tokens, at 1.11 times that level. With Qwen3-4B on vLLM 0.32.0 and one RTX 3090, and in a test fixed in advance, a three-minute burst of unrelated requests left the engine without its cache, its backlog growing, for all 75 minutes we watched, on 4 of 4 schedules pre-screened to avoid surges and stay near the planned load; without the burst, it kept its cache. The median time to first token rose from 0.1 s to about three minutes. Halving the load cleared the backlog in 40 to 50 minutes; the cache came back, and the original load then ran normally. On five other schedules, watched for 50 minutes, the failure persisted in 5 of 5 runs when each turn waited for the previous reply, as an agent's does, but in 0 of 5 when turns were sent at planned times, even before the previous reply had ended, which no agent can do. How much of that difference comes from this overlap is not known. Load tests for agents should include a burst, make turns wait for replies, and keep watching long after the burst ends. Results cover one model, one GPU and synthetic conversations, in a setup chosen so that the failure could appear.

\end{abstract}
\section{1 Introduction}

An agent built on a large language model (LLM) works in a loop: it sends a prompt, reads the reply and, a few seconds later, sends a longer prompt that repeats everything before it. A serving engine with a prefix cache keeps the key-value (KV) state of prompts it has already processed, so a follow-up turn whose prefix is still cached (a \emph{hit}) processes only its new tokens. The savings are large: here, a session that misses on every turn does 6.2 times the prompt processing (prefill) of one whose follow-up turns all hit (§3.2). In vLLM the cache has no space of its own. KV state lives in one fixed pool on the GPU, and a finished request's prefix stays cached only in blocks that no running request needs. When more requests run at once, the cache shrinks.

That coupling makes a \emph{metastable failure} possible: a trigger pushes a system into a bad state, and a sustaining effect keeps it there after the trigger is gone (Bronson et al.~2021). Recent preprints from four groups, not yet peer reviewed, report such a failure in agent serving (Lu et al.~2026; Valse and Jannesari 2026; Huang and Liu 2026; Dai et al.~2026). In each, a \emph{burst} of extra arrivals, most lasting one to fifteen minutes, left the engine \emph{cold}, that is, without reuse, slow and backlogged; without the burst it mostly stayed \emph{warm}, keeping its reuse and a short queue. All four describe the same loop: slower turns keep more sessions active, the active sessions outgrow the cache, every turn recomputes its whole prompt, and the turns slow further. Figure 1 draws the loop as it would run through vLLM's pool. We call this self-sustaining cold state the \emph{trap}; in measurements we use \emph{cold} (§3.4).

\begin{figure}[tbp]
\noindent\pandocbounded{\includegraphics[keepaspectratio,alt={The trap as a sequence of steps}]{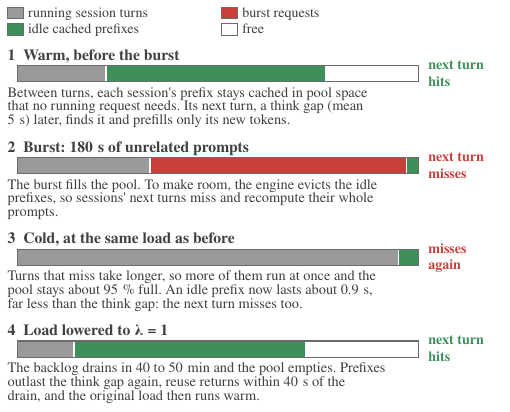}}
\par\smallskip
\leftskip=0pt\rightskip=0pt\parfillskip=0pt plus 1fil\relax
\textbf{Figure 1.} The trap, step by step, with the KV pool drawn as a bar at each step. Steps 1, 2 and 4 summarize what the runs show (§4.2); the reasons given in steps 3 and 4, how long an idle prefix lasts, are the account of §5.2, put together after the fact rather than tested as a model. A schematic, not data: the shares in the bars are illustrative except step 3's 95 \%.
\end{figure}

In all four, prompts grow past 10 thousand tokens. In the first three, the bursts were tested at loads of at least 1.35 times the engine's \emph{all-miss capacity}, the rate it completes when saturated and every turn misses (our arithmetic, Table 1); Dai et al.~state no such ratio. A successor to Valse and Jannesari's report (Valse et al.~2026; we cite its version 1 throughout), posted on 17 December 2026, after our runs had ended, goes lower. At 1.25 times, 4 of 4 runs with a 200-session burst lost their hits, while 4 of 4 controls kept them. At 1.15 times, all 12 runs with a burst and no cap lost them, though we found no run without the burst at that load. So our load, 1.11 times, is close to theirs, but our prompts are much shorter. Does the trap need such long prompts? It can last only in a window of loads. Below the all-miss capacity, the engine works off its queue even when every turn misses; above the \emph{warm capacity}, the rate it sustains when follow-up turns hit, it is overloaded even with the cache (§2.2). The shorter the prompts, the less a miss costs compared with a hit, and the narrower the window. Valse and Jannesari met such a window on one GPU, between 1 and 1.3 times the all-miss capacity, and found it too narrow for their rules to place a test. Our own first setups, with a 512-token system prompt, produced no cold state in 30 trigger runs, though in the one setup where we measured the all-miss capacity, the loads we tested lay at or below it (Appendix A.2). Our first question is therefore: can a burst trap the engine when prompts are short and the window is narrow?

The reports also leave open how the trap ends. As first posted, none of the first three observed, on hardware, the cache return after the load was lowered without refusing, pausing or holding back sessions (Table 1); one of Dai et al.'s 23 paired overload runs on default vLLM recovered on its own. The successor to Valse and Jannesari's report saw it too: after cuts to 0.80 of the all-miss capacity or less, hits returned in every synthetic SGLang run, and after cuts to 0.80, in 4 of 4 runs on vLLM. Our second question, open when we ran our tests, is: does the trap end once the load falls, without refusing, pausing or holding back sessions?

We serve Qwen3-4B with vLLM 0.32.0 on one RTX 3090, with agent loops of eight turns, prompts of 2 to 4 thousand tokens and exponential think times of mean 5 s. The load, λ = 2.0 requests per second, is 1.11 times the all-miss capacity and below the warm capacity (2.2 to 2.8 req/s; §4.1). The trigger is a three-minute burst of unrelated single requests (Figure 2).

\begin{figure}[tbp]
\noindent\pandocbounded{\includegraphics[keepaspectratio,alt={The return to warm, seed 61}]{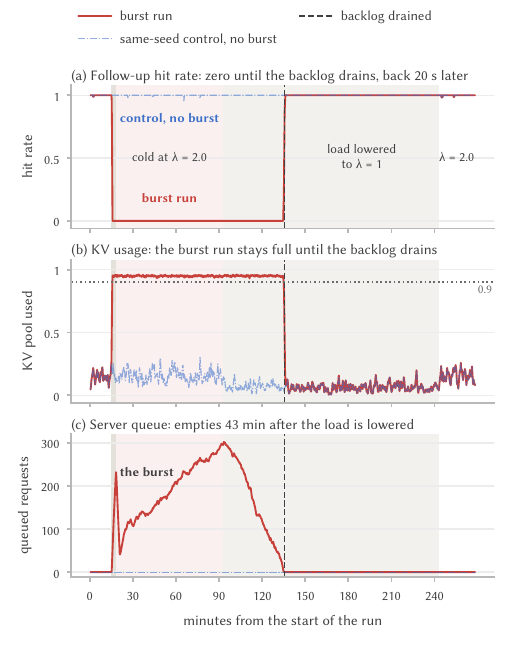}}
\par\smallskip
\leftskip=0pt\rightskip=0pt\parfillskip=0pt plus 1fil\relax
\textbf{Figure 2.} The burst run stays cold for the 75 minutes it is watched at λ = 2.0 and is warm again once a lower load has drained its backlog. Seed 61: the burst run (red) against its same-seed control without a burst (blue, faint). Dashed line: the backlog drains, 43 minutes after the load is lowered; the hit rate is back 20 s later. Dotted line: KV usage 0.9, the level the turn-release criterion of Table 4 requires. Curves are trailing 30 s means; the queue counts released requests only.
\end{figure}

We claim neither the failure nor its loop as new: at least four groups report both. What we add is where it appears, how it ends, and what a load test needs to see it:

\begin{enumerate}
\def\labelenumi{\arabic{enumi}.}
\tightlist
\item
  \emph{The trap forms with short prompts in a narrow window.} In a pre-specified test, the burst left the engine cold for the whole 75 minutes observed on 4 of 4 pre-screened schedules, while the same schedules without the burst stayed warm. Over these runs and the one that fixed the design, the median time to first token rose from 0.10 s before the burst to 159 to 211 s at the end of the window (§4.2).
\item
  \emph{It ends once the load falls, with no session refused, paused or held back.} At 56 \% of the all-miss capacity the backlog drained, as Valse and Jannesari's model predicts. This took 40 to 50 minutes; reuse returned within 40 s of the drain, and the original load then ran normally (§4.2). Valse et al.~(2026) also report hits returning after load cuts; we measured how long the drain took and how soon reuse returned after it, then restored the original load.
\item
  \emph{The release rule is a hidden test setting.} A turn can wait for the previous reply (\emph{closed loop}), go out on a fixed schedule, reply or not (\emph{open loop}), or wait for the later of the two (\emph{held}; §3.2, Figure 3). On the same seeds and burst, closed-loop and held turns stayed cold in 5 of 5, and open-loop turns recovered in 5 of 5 (§4.3, Figure 5). But an open-loop turn could be sent while the previous one was still running, and so find its prefix in use, which an agent cannot do, because it reads each reply before writing its next turn. How much of the recovery this explains is not known. Most load generators we surveyed that send sessions wait for the reply by default, but a few modes release open loop (§5.3, Table 12), and a test in such a mode may miss the failure.
\end{enumerate}

These results hold for one configuration, which we chose so that a cold state could last; they show that the trap can form with short prompts, not that it usually does. The state meets the usual definition of a metastable failure, but one of our own six stricter conditions, fixed in advance, failed (§5.1). Every test was specified in an append-only log before its runs or, for runs already made, before its analysis; the paper marks each test written after related data and each analysis made after the fact (§3.6). §7 lists what the results do not show. This paper shortens a 29-page version with the same title (22 December 2026, \url{https://arxiv.org/abs/2612.37815v1}), which we cite as our long version. The run data and code are released (Appendix A.4).

\section{2 Background}

\subsection{2.1 The KV pool and the prefix cache}

An LLM serving engine keeps the key and value vectors of every token of every request it is processing, the request's KV state, in a memory pool on the graphics processing unit (GPU; Kwon et al.~2023). The pool's space limits how many requests run together, and a running request's state grows with every token it generates. A prompt that begins with an already processed prefix reuses its stored KV state through the prefix cache (Zheng et al.~2024), and the hit rate is the share of prompt tokens served from the cache. In vLLM the cache is not a fixed size: idle cached prefixes occupy free pool blocks, and are evicted, roughly least recently released first, when new blocks are allocated (vLLM project, n.d.). Only when no free block is left does the engine preempt running requests and recompute their state later, so the cache gives way first. A miss costs more the longer the prefix lost.

\subsection{2.2 Metastable failures and turn release}

A metastable state (§1) can persist only at a load the system sustains while warm but not while cold. For a prefix cache this takes a concrete form. The load must lie above the \emph{all-miss capacity}: the rate at which the saturated engine completes requests when no turn finds its prefix cached, measured with caching off (1.80 req/s here). It must also lie at or below the \emph{warm capacity}: the highest request rate the engine keeps up with when follow-up turns hit (2.2 to 2.8 req/s here; §3.5, §4.1). We call such a load \emph{vulnerable}, as in Bronson et al.'s look-aside cache (2021, §2.2) and Lu et al.'s fluid model (2026, §5.1, §5.3). Below the all-miss capacity even a cold engine eventually works off its backlog, though it can take hours (Valse and Jannesari 2026, Proposition 1); here the cache also returned (§4.2). Above the warm capacity even a healthy engine falls behind. Our cold state does not settle: its backlog keeps growing (§5.1).

Load generators differ in when they send a session's next turn. A real agent cannot send it before reading the reply, so sessions arrive independently but each session's turns are closed: in Schroeder et al.'s terms (2006), the system is \emph{partly open} (Lu et al.~2026, §2). We call the rule that waits for the reply \emph{closed loop}, and the rule that sends each turn at a scheduled time, whatever the replies, \emph{open loop} (§3.2).

\subsection{2.3 The cache trap in agent serving}

Preprints from four groups report the failure this paper studies (Table 1; Appendix D). All serve prompts that grow far past ours. The first three tested bursts at loads 1.35 times their all-miss capacity or more; the successor to Valse and Jannesari's report also did so at 1.25 and 1.15 times (Valse et al.~2026, Tables 2 and 18), close to our 1.11. In the first three each turn waits for the previous reply; Dai et al.~do not state their rule explicitly, and none of the four tests what the rule changes. A cap on sessions prevented the trap where it was tested, and parking or pausing sessions rescued most trapped runs. As first posted, none of the first three saw the cache return on hardware after the load was lowered without refusing, pausing or holding back sessions; the successor does (§4.2). Two of them also find that the degraded state keeps growing rather than settling: Valse and Jannesari call it ``transient (the backlog grows), not a second stationary state'' (their App. E.4), and in Lu et al.'s fluid model the number of active sessions keeps growing once it passes an unstable equilibrium (their §5.1, Fig. 9a).

\begin{table*}[tp]
\leftskip=0pt\rightskip=0pt\parfillskip=0pt plus 1fil\relax
\textbf{Table 1.} Three of the preprints and this study. Ratios of load to the all-miss capacity are our arithmetic from their numbers (Appendix D); Lu et al.'s 32.9 calls each is 7,108 calls over 216 trajectories. The load row divides each study's load by its all-miss capacity: above 1, the engine falls behind once its cache is lost. \textsuperscript{a}Our rough estimate; they report no all-miss capacity. \textsuperscript{b}0.035 and 0.04 sessions/s against their 1/S ≈ 0.013, synthetic workload. \textsuperscript{c}Latency-based parking: 5 of 7. \textsuperscript{d}Their report as first posted; a successor (Valse et al.~2026, version 1) reports hits returning after rate cuts to 0.80 of the all-miss capacity, in 4 of 4 runs on vLLM (its Table 1 and Fig. 2). \textsuperscript{e}The successor: at 1.25, 4 of 4 runs with a 200-session burst lost their hits and 4 of 4 controls kept them (its Table 2, App. B.1); at 1.15, 12 of 12 uncapped burst runs lost them, in a test that lists no run without the burst (its Table 18). Not all met its stricter rule for a trap (Appendix D). The fourth, Dai et al.~(2026), is not in the table because it states no all-miss capacity.
\par\smallskip
\noindent\begin{tabular}{@{}
  >{\raggedright\arraybackslash}p{(\linewidth - 8\tabcolsep) * \real{0.1765}}
  >{\raggedright\arraybackslash}p{(\linewidth - 8\tabcolsep) * \real{0.2059}}
  >{\raggedright\arraybackslash}p{(\linewidth - 8\tabcolsep) * \real{0.2059}}
  >{\raggedright\arraybackslash}p{(\linewidth - 8\tabcolsep) * \real{0.2059}}
  >{\raggedright\arraybackslash}p{(\linewidth - 8\tabcolsep) * \real{0.2059}}@{}}
\toprule\noalign{}
\begin{minipage}[b]{\linewidth}\raggedright
\end{minipage} & \begin{minipage}[b]{\linewidth}\raggedright
Lu et al.
\end{minipage} & \begin{minipage}[b]{\linewidth}\raggedright
Valse and Jannesari
\end{minipage} & \begin{minipage}[b]{\linewidth}\raggedright
Huang and Liu
\end{minipage} & \begin{minipage}[b]{\linewidth}\raggedright
This study
\end{minipage} \\
\midrule\noalign{}
Engine & SGLang, separate prefill and decode GPUs & SGLang and vLLM 0.32.0, data-centre GPUs & vLLM 0.20 on MI300X; SGLang & vLLM 0.32.0, one RTX 3090 \\
Sessions & agent traces, median prompt ≈ 26k tokens, 32.9 calls each & 2k tokens + 650 a turn, mean 14.76 turns & 6k to 37k tokens, 25 turns, shared 2k system prompt & 2,176 to 3,968 tokens, 8 turns, unique system prompt \\
Load / all-miss capacity & ≈ 1.6\textsuperscript{a} & from a nominal 1.35; later 1.25 and 1.15\textsuperscript{e} & ≈ 2.7 to 3.1\textsuperscript{b} & 1.11 (§4.1) \\
Turn release & after the previous call & after the previous call & after the previous call & closed, open and held, by arm \\
Load lowered after the trap & simulator: returns at 0.2--0.4 of the pre-surge rate & ``cannot show recovery within the run''; a 3600 s stop cleared it by refusing sessions\textsuperscript{d} & ``No run's cache re-formed while observed'' & warm again after a drop to λ = 1, no session refused \\
Session cap & a controller, BASIN, partly prototyped; the full policy simulated & prevents; engaged inside a trap, rescued 9 of 9 & prevents (0 of 10); gateways that park sessions against the pool's capacity recover 7 of 7\textsuperscript{c} & no seed cold (0 of 5); a cap of 40: 2 of 3 cold; a pausing cap inside the state: reuse back within 240 s in 1 of 3, before the drain in 3 of 3 (§4.4) \\
\bottomrule\noalign{}
\end{tabular}
\end{table*}

\section{3 Method}

\subsection{3.1 Setup}

We served Qwen3-4B with vLLM 0.32.0 on one RTX 3090, as one replica reached directly with no gateway; the server ran at vLLM's defaults apart from the flags in Table 2, two flags that only add reporting (KV-cache metrics and cached-token details) and, outside the capacity sweeps, development mode (Appendix A.1). Table 2 gives the setup. The workload was chosen so that a cold state could exist at all (Appendix A.2).

\begin{table*}[tp]
\leftskip=0pt\rightskip=0pt\parfillskip=0pt plus 1fil\relax
\textbf{Table 2.} The setup. Further detail (host, driver, software versions, the model snapshot) is in Appendix A.1.
\par\smallskip
\noindent\begin{tabular}{@{}
  >{\raggedright\arraybackslash}p{(\linewidth - 2\tabcolsep) * \real{0.2195}}
  >{\raggedright\arraybackslash}p{(\linewidth - 2\tabcolsep) * \real{0.7805}}@{}}
\toprule\noalign{}
\begin{minipage}[b]{\linewidth}\raggedright
Component
\end{minipage} & \begin{minipage}[b]{\linewidth}\raggedright
Value
\end{minipage} \\
\midrule\noalign{}
GPU & NVIDIA RTX 3090, 24 GiB, power limit 350 W \\
Engine & vLLM 0.32.0, one replica, no gateway; prefix caching on, chunked prefill, first-come-first-served scheduling; \texttt{-\/-max-\allowbreak{}num-\allowbreak{}seqs} 256; \texttt{-\/-max-\allowbreak{}num-\allowbreak{}batched-\allowbreak{}tokens} 2048, the default on this card; seed 0 \\
Model & Qwen3-4B, bfloat16 \\
KV pool & 96,656 tokens (GPU memory utilization 0.92) \\
Sessions & 8 turns; a 2048-token system prompt unique to the session; each turn adds a 128-token message and a 128-token stand-in for each earlier reply; prompts of 2176 to 3968 tokens; random token ids \\
Output & exactly 128 tokens per request \\
Think gap & exponential, mean 5 s \\
Load & sessions start as a Poisson process at rate λ/8, so the load is λ requests per second; λ = 2.0 unless stated \\
Burst & unrelated single 2944-token prompts arriving as a Poisson process at 2.4 req/s from 900 s to 1080 s (432 expected) \\
Client & one aiohttp client on its own core of the server's 8-core virtual machine, a new connection per request, no timeouts, no retries; \texttt{/\allowbreak{}v1/\allowbreak{}completions} with token-id prompts, streamed, temperature 0, end-of-sequence ignored (\texttt{ignore\_\allowbreak{}eos}), \texttt{max\_\allowbreak{}tokens} = \texttt{min\_\allowbreak{}tokens} = 128 \\
Recorder & server metrics and GPU state read every 1 s, on its own core \\
\bottomrule\noalign{}
\end{tabular}
\end{table*}

\subsection{3.2 Workload and turn release}

\textbf{Sessions} are as in Table 2; turn k's prompt is 2176 + 256(k − 1) tokens, and a prefix is shared only within its own session (Appendix A.3). A follow-up turn that hits prefills about 256 new tokens, and a miss prefills the whole prompt. A session that misses on every turn does 6.2 times the prefill work of one whose follow-up turns all hit; a session whose follow-up turns all hit has a hit rate of 0.84.\footnote{6.2 = 24,576 / (2176 + 7 × 256), the session's prompt tokens over those it prefills when every follow-up turn hits; 0.84 = 20,608 / 24,576.}

Each session's system prompt is its own, so a hit can come only from that session's earlier turns. A prompt shared by all sessions would stay cached while any running request holds it, since vLLM evicts only blocks that no running request uses (\texttt{BlockPool} in vLLM 0.32.0's \texttt{vllm/\allowbreak{}v1/\allowbreak{}core/\allowbreak{}block\_\allowbreak{}pool.\allowbreak{}py}); it would add hits that a burst would not remove while session requests keep running, and the aggregate hit rate would then hide the loss of each session's own context. It would also make a miss cheaper, since only the private part would be recomputed. Huang and Liu's sessions share a 2-thousand-token system prompt, and in their degraded state the token-weighted hit ratio of 0.10 to 0.12 is that prompt alone (Huang and Liu 2026, §4).

\textbf{Turn release.} A turn is released under one of three rules, fixed per run (Figure 3):

\begin{itemize}
\tightlist
\item
  \emph{closed loop}: a gap after the previous reply ends;
\item
  \emph{open loop}: a gap after the previous turn's scheduled time, whether or not its reply has arrived;
\item
  \emph{held}: at the later of its open-loop time and the previous reply's end, the rule AIPerf's documentation describes for its default trace replay (NVIDIA AIPerf documentation), run in our own generator.
\end{itemize}

The open-loop schedule is synthetic: a session's turns are a think gap apart, with no reply time between them (§4.3).

\begin{figure}[tbp]
\noindent\pandocbounded{\includegraphics[keepaspectratio,alt={The three turn-release rules}]{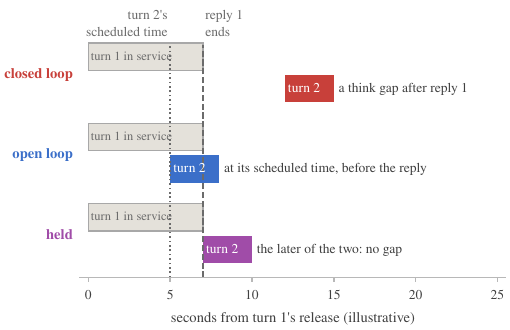}}
\par\smallskip
\leftskip=0pt\rightskip=0pt\parfillskip=0pt plus 1fil\relax
\textbf{Figure 3.} The three turn-release rules, for one session whose first reply (grey) outlasts the planned think gap. Closed loop: turn 2 is released a think gap after the reply ends. Open loop: at its scheduled time, while turn 1 is still in service. Held: at the later of the two, so with no gap after a late reply. The times are illustrative.
\end{figure}

A seed fixes the session starts, the gaps and the burst's prompts, written to disk before the run. The burst draws from its own generator, so a burst run and its control share the session schedule exactly.

\subsection{3.3 Experiments}

Most experiments are built from \emph{pairs} of runs on one \emph{seed}, which fixes the session schedule. The \emph{control} runs that schedule alone, so it shows what the engine does when nothing pushes it; the \emph{burst run} adds the burst of Table 2. The burst takes the offered load to 4.4 req/s (2.0 + 2.4), above the warm capacity by design; every burst test judges the engine after it has ended, at the cell's own load. Each run starts its own server process with an empty cache, and the 600 s before the burst are its \emph{baseline}. A burst run counts only if the burst fills the pool (peak KV usage ≥ 0.95). A \emph{cell} is one setting (load, release rule, cap or token budget) run on several seeds, and an \emph{arm} is one of the settings that a test compares. Table 3 lists the experiments of the main text; the others (the token budget, the surge test, a cache wipe and the rest) are in Appendix B.

An automatic update changed the host's Linux kernel partway through the study. The earlier matrix and the replication ran on the \emph{earlier kernel}, every other run in Tables 5 and 11 on the \emph{later kernel}; the turn-release contrast was repeated with every arm on the later one, with the same result (§4.3; Appendix A.1).

\begin{table*}[tp]
\leftskip=0pt\rightskip=0pt\parfillskip=0pt plus 1fil\relax
\textbf{Table 3.} The experiments of the main text: closed-loop turns at λ = 2.0 and \texttt{-\/-max-\allowbreak{}num-\allowbreak{}batched-\allowbreak{}tokens} 2048 unless stated. The observation window starts when the burst ends. One run outside this table, the long run at λ = 2.2 on seed 12 (Appendix B.2), also had no control. Run lengths and seed counts were set before each experiment's runs; only the earlier matrix stopped early, by a futility rule also set in advance (Appendix B.2).
\par\smallskip
\noindent\begin{tabular}{@{}
  >{\raggedright\arraybackslash}p{(\linewidth - 8\tabcolsep) * \real{0.1458}}
  >{\raggedright\arraybackslash}p{(\linewidth - 8\tabcolsep) * \real{0.2812}}
  >{\raggedright\arraybackslash}p{(\linewidth - 8\tabcolsep) * \real{0.1354}}
  >{\raggedright\arraybackslash}p{(\linewidth - 8\tabcolsep) * \real{0.2188}}
  >{\raggedright\arraybackslash}p{(\linewidth - 8\tabcolsep) * \real{0.2188}}@{}}
\toprule\noalign{}
\begin{minipage}[b]{\linewidth}\raggedright
Experiment
\end{minipage} & \begin{minipage}[b]{\linewidth}\raggedright
Turn release and setting
\end{minipage} & \begin{minipage}[b]{\linewidth}\raggedright
Seeds
\end{minipage} & \begin{minipage}[b]{\linewidth}\raggedright
Observed after the burst
\end{minipage} & \begin{minipage}[b]{\linewidth}\raggedright
Control
\end{minipage} \\
\midrule\noalign{}
Earlier matrix (Appendix B.2) & closed loop & 2--6 & 1500 s & own \\
Replication (§4.2) & closed loop & 15--19 & 3000 s & own \\
Long window (§4.2) & closed loop & 43, then 61, 68, 72, 79 & 4500 s; then λ = 1 for 9000 s (\emph{the drop}) and λ = 2.0 for 1500 s (\emph{the return}) & own, through the drop and the return \\
Turn release, first open-loop runs (§4.3) & open loop at λ = 2.0 and 2.5 & 15--19; 15--17 at 2.5 & 3000 s & none (§4.3 says why) \\
Turn release, repeat and held (§4.3) & all three rules; open loop also at λ = 2.73 & 15--19 & 3000 s & own, except closed loop, which reuses the replication's controls from the earlier kernel \\
Session caps (§4.4, Appendix B.5) & a cap at each seed's control peak (25--29); a cap of 40; a pausing cap of 22 from 1980 s & 15--19; 15--17; 15, 17, 19 & 3000 s & none; compared with uncapped runs on the same seeds \\
\bottomrule\noalign{}
\end{tabular}
\end{table*}

\subsection{3.4 Measurements and outcomes}

From the client's request log and the server's metrics, read every second, we use:

\begin{itemize}
\tightlist
\item
  \textbf{service-level objective (SLO) attainment:} the share of requests whose first token arrives within 1.0 s. A request still unfinished 300 s after the last arrival counts as a miss.
\item
  \textbf{hit rate:} prefix-cache hits over queries, from the server's counters, burst requests included (0.84 when warm).
\item
  \textbf{follow-up hit rate:} the token-weighted share of the previous turn's prompt that a follow-up turn finds cached (1.0 when warm). In the text, reuse means this measure. Valse and Jannesari instead count a turn as a hit when more than half its prompt is cached.
\item
  \textbf{server queue:} requests waiting at the server.
\item
  \textbf{backlog:} session turns planned and not yet completed, released or not, burst requests excluded. It is counted against the planned schedule, so it means the same under every release rule.
\item
  \textbf{sessions in service:} sessions from their first turn's release to their last reply.
\item
  \textbf{KV usage:} the share of the pool held by running requests. vLLM's metric leaves out idle cached prefixes, which sit in the free-block queue (\texttt{BlockPool.\allowbreak{}get\_\allowbreak{}usage} in vLLM 0.32.0's \texttt{vllm/\allowbreak{}v1/\allowbreak{}core/\allowbreak{}block\_\allowbreak{}pool.\allowbreak{}py}; vLLM project, n.d.; He 2026, §7).
\item
  \textbf{preemptions:} requests the engine evicted from the running batch to recompute later, from its counter.
\end{itemize}

\textbf{Latency.} Time to first token (TTFT) runs from a request's planned time for a session's first turn and for burst requests, and from its release, when the client sends it, for a follow-up turn (Appendix A.3). Under closed-loop and held release this leaves out the time a turn waits for a slow reply before it is released (\emph{coordinated omission}); the backlog, which counts those turns, covers that blind spot (§4.2).

Each run is assessed on its last 600 s of observation, its \emph{end window}, against its own baseline, by the tests of Table 4, fixed before its data were seen except where stated below. A run that is neither cold nor recovered is reported and not counted. A seed counts only if its control is recovered, by the same test, and its burst run is cold.

The cold test's clause (d), the \emph{whole-window test}, rules out a backlog that is only slow to clear and a slowdown that the schedule's own load explains. It was written after related data (§3.6). The turn-release criterion is the same for every arm; SLO attainment cannot compare the arms, because their latencies start from different origins.

\suppressfloats[t]
\begin{table*}[tp]
\leftskip=0pt\rightskip=0pt\parfillskip=0pt plus 1fil\relax
\textbf{Table 4.} Outcome labels. Differences of shares are absolute; a run's baseline is its 600 s before the burst. The warm-baseline test is the only warm check, and a run that fails it is not counted.
\par\smallskip
\noindent\begin{tabular}{@{}
  >{\raggedright\arraybackslash}p{(\linewidth - 4\tabcolsep) * \real{0.1613}}
  >{\raggedright\arraybackslash}p{(\linewidth - 4\tabcolsep) * \real{0.2473}}
  >{\raggedright\arraybackslash}p{(\linewidth - 4\tabcolsep) * \real{0.5914}}@{}}
\toprule\noalign{}
\begin{minipage}[b]{\linewidth}\raggedright
Label
\end{minipage} & \begin{minipage}[b]{\linewidth}\raggedright
Meaning
\end{minipage} & \begin{minipage}[b]{\linewidth}\raggedright
Test
\end{minipage} \\
\midrule\noalign{}
Warm baseline & the engine keeps up with reuse before the burst & SLO attainment at least 0.98 over the baseline \\
Cold & reuse lost and the engine backlogged at an unchanged load & (a) in the end window, SLO attainment at least 0.10 below baseline and the hit rate at least 0.06 below baseline; \newline (b) no sign of recovery: neither the hit rate up by 0.06 nor SLO attainment up by 0.05 against the 600 s before; \newline (c) the server queue does not shrink fast enough to empty within 3600 s; \newline (d) from 600 s after the burst to the end, a completion rate (requests completed per second) below min(λ, the window's planned rate) and a server queue that is never empty for 30 s in a row \\
Recovered & back to baseline & in the end window, SLO attainment within 0.02 and the hit rate within 0.06 of baseline, and a mean server queue at most one request longer \\
Cold, turn-release criterion & one test for every arm of the turn-release test & follow-up hit rate at least 0.06 below baseline, mean server queue more than one request above it, and mean KV usage at least 0.9 \\
Recovered, turn-release criterion & back to baseline, by the same yardstick & follow-up hit rate within 0.06 of baseline and server queue within one request of it \\
\bottomrule\noalign{}
\end{tabular}
\end{table*}

\subsection{3.5 Capacities and the feasibility check}

We measure the two capacities of §2.2 with sweeps of the planned rate, one 900 s run per rate: the \textbf{all-miss capacity} c\textsubscript{miss} with caching off, from the saturated runs, and the \textbf{warm capacity} c\textsubscript{warm} with caching on, as the highest rate at which the engine keeps up with its planned load (the \emph{keep-up rule}; thresholds in Appendix B.1). The \textbf{load ratio} is λ / c\textsubscript{miss}. Before testing a load we check that c\textsubscript{miss} \textless{} λ ≤ c\textsubscript{warm}, a check we added after 30 trigger runs at loads chosen without it had produced no cold run (Appendix A.2).

\subsection{3.6 Pre-specification, review and statistics}

Before each test's runs or, for runs already made, before its analysis, we wrote its question, thresholds, analysis code and a numeric prediction into an append-only log and committed the code. Where a test was written after related data, the text says so. The log's timestamps are the first author's own commits, not a third-party registry; we therefore call the tests \emph{pre-specified} rather than pre-registered. An index of every pre-specification, with its outcome rule, prediction and result, is released with the code (Appendix A.4); the log itself is not published. Before each entry was fixed, a separate reviewing session (a language-model agent, not an author) looked, from the entry and the code change alone, for a trace on which the verdict would be wrong and for the strongest rival explanation.

\textbf{One test replaced after related data.} The earlier matrix was judged by a \emph{per-span test}, on each 300 s span after the burst. Every burst run there ended cold beside a warm control, yet the test passed only 2 of 5: two seeds failed because a span's planned load varies by more than the cold engine's shortfall (2.0 − 1.75 = 0.25 req/s), and one missed the baseline check (Appendix B.2). We then wrote the whole-window test (Table 4, clause d) and applied it only to new seeds, the replication's first; Table 5 gives both tests' counts.

\textbf{Counting.} A run is used only if every automatic validity check passes (Appendix A.3); invalid runs are kept, reported and rerun unchanged. We report k of n seeds per cell with one-sided 95 \% Clopper--Pearson bounds, do not pool cells, and have a single control run per pair.

\textbf{Screening.} Near c\textsubscript{warm}, runs without a trigger can go cold by themselves, in every case seen so far after a surge in the schedule's own planned arrivals, once with a 120 s peak of only 3.05 req/s; the surge threshold was chosen after such departures were seen (Appendix B.3, B.2). We therefore report every control and treat a cell whose controls do not stay warm as untested. Before any run, the long-window schedules were \emph{screened}: no planned 120 s peak of 3.2 req/s or more, which 70 to 92 \% of fresh schedules meet, and a planned load within 5 \% of λ in the windows tested, which did the selecting: 34 of the 38 schedules examined for the last four seeds failed (Appendix A.3). Bounds on screened seeds describe schedules that pass the screen. The replication's seeds were not screened and have no such peak.

\textbf{Use of AI tools.} This study is the authors' work: we defined the questions, designed the study and made every decision on runs, thresholds and interpretation. AI coding tools assisted under our direction with implementation and with running the experiments. We reviewed all code and results and take full responsibility for the content.

\section{4 Results}

Sections 4.1 to 4.3 each lead with a finding; §4.4 states its result in its heading. The counts and bounds of every cell are in Table 5, and the cap cells' in Table 11 (Appendix B.5). Further results are in Appendix B, and the conditions for metastability in Appendix C; the artifact's provenance file names the runs and analysis behind every count.

\subsection{4.1 The studied load sits just above the all-miss capacity}

\textbf{Finding 1.} \emph{The load studied, λ = 2.0, lies in the vulnerable range: it is 1.11 times the all-miss capacity and 71 to 91 \% of the closed-loop warm capacity, so a cold state can persist there.}

Above λ = 2.0 the no-burst controls did not all stay warm, and at 2.0 all sixteen closed-loop controls did (Appendix B.2).

\textbf{All-miss capacity.} With closed-loop turns it is 1.80 req/s, inside the pre-specified 1.70 to 1.80 (seed 0, one 900 s run per rate from 2.5 to 4.0); two later sweeps and a re-reading of the first lie within 2.2 \% of it (Appendix B.1). The load studied is therefore 1.11 times the all-miss capacity; the rate completed at λ = 2.0 itself and by the cold burst runs is in Appendix B.1. With open-loop turns it is 1.681 req/s, 6.5 \% less.

\textbf{Warm capacity.} With closed-loop turns it is 2.4 req/s on seed 0 (2.2 in a second sweep on the same seed) and 2.8 on seed 1; with open-loop turns, 3.0 req/s. It depends on the schedule as much as on the engine: on seed 0 the runs above it went cold after a 120 s surge in their own planned arrivals (Appendix B.1; our long version, Appendix B.4). Figure 4 shows four sweeps: closed and open loop, each with caching on and off.

\begin{figure}[tbp]
\noindent\pandocbounded{\includegraphics[keepaspectratio,alt={Throughput against planned rate}]{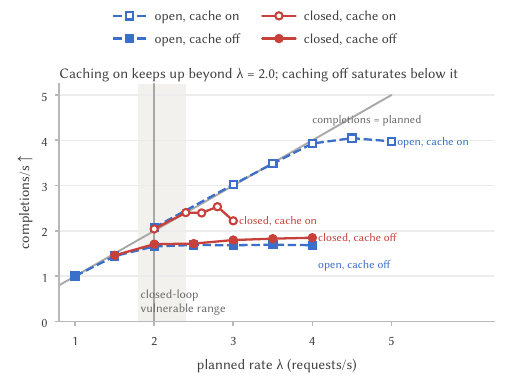}}
\par\smallskip
\leftskip=0pt\rightskip=0pt\parfillskip=0pt plus 1fil\relax
\textbf{Figure 4.} With caching on the engine keeps up beyond the cell studied; with caching off it saturates below it. Completions per second against the planned rate λ, caching on (hollow markers) and off (filled markers), closed-loop (red) and open-loop (blue) turns; one run per rate. Grey diagonal: completions equal to the planned rate. Shaded: the closed-loop vulnerable range on this schedule, from the all-miss capacity (1.80 req/s) to the warm capacity (2.4 req/s). Vertical line: the cell studied, λ = 2.0. The open-loop cache-off point at λ = 1.5 lies near the diagonal but fails the keep-up rule (§3.5), which compares completions with the planned rate and limits how fast the server queue may grow; that arm keeps up only to 1.0 req/s.
\end{figure}

\textbf{Caveat.} The closed-loop capacities rest on two schedules and the open-loop all-miss capacity on one, and both move with the schedule and the scheduler's token budget (Appendix B.1; §7, items 1, 2 and 4).

\subsection{4.2 The cold state forms, lasts and ends}

\textbf{Finding 2.} \emph{A 180 s burst left the engine cold beside a warm control, and the cold state outlasted a 4500 s window.}

\begin{table*}[tp]
\leftskip=0pt\rightskip=0pt\parfillskip=0pt plus 1fil\relax
\textbf{Table 5.} Every pre-specified cell of §4.2 and §4.3, at λ = 2.0 unless stated and \texttt{-\/-max-\allowbreak{}num-\allowbreak{}batched-\allowbreak{}tokens} 2048, with k of n seeds under each cell's own test; cells are not pooled. Bounds: one-sided 95 \% Clopper--Pearson (lower when k = n, upper when k = 0, otherwise a two-sided 90 \% interval). Fixed: R, test written before the runs; * after the earlier matrix's data (§3.6); † after the runs on seeds 15--17 but before their analysis, and before the runs on seeds 18 and 19 and the open-loop runs; ‡ before these runs, after the closed-loop repeat's results. Applied after the fact to the first two rows, the turn-release criterion agrees with their counts, and no run in the table fell between cold and recovered. The probability each pre-specification gave its outcome is in the artifact. Table 11 gives the cap cells.
\par\smallskip
\noindent\begin{tabular}{@{}
  >{\raggedright\arraybackslash}p{(\linewidth - 8\tabcolsep) * \real{0.3548}}
  >{\raggedright\arraybackslash}p{(\linewidth - 8\tabcolsep) * \real{0.0968}}
  >{\raggedright\arraybackslash}p{(\linewidth - 8\tabcolsep) * \real{0.3226}}
  >{\raggedright\arraybackslash}p{(\linewidth - 8\tabcolsep) * \real{0.1398}}
  >{\raggedright\arraybackslash}p{(\linewidth - 8\tabcolsep) * \real{0.0860}}@{}}
\toprule\noalign{}
\begin{minipage}[b]{\linewidth}\raggedright
Cell
\end{minipage} & \begin{minipage}[b]{\linewidth}\raggedright
Seeds
\end{minipage} & \begin{minipage}[b]{\linewidth}\raggedright
Result, k of n
\end{minipage} & \begin{minipage}[b]{\linewidth}\raggedright
Bound
\end{minipage} & \begin{minipage}[b]{\linewidth}\raggedright
Fixed
\end{minipage} \\
\midrule\noalign{}
\emph{§4.2, each cell's own test} & & & & \\
Burst, 3000 s window (the replication) & 15--19 & cold beside a recovered control: 5 of 5 (3 of 5 by the earlier per-span test) & ≥ 0.549 (0.189--0.924) & R* \\
Burst, 4500 s window, then the drop and the return & 61, 68, 72, 79 & cold beside a warm control, drained, recovered at the return: 4 of 4 (1 of 1 on seed 43, which fixed the design) & ≥ 0.473 (≥ 0.050) & R \\
\emph{§4.3, the turn-release criterion} & & & & \\
Closed loop (the replication's runs, judged by this criterion) & 15--19 & cold: 5 of 5 & ≥ 0.549 & † \\
Open loop, no control & 15--19 & cold: 0 of 5 & ≤ 0.451 & R \\
Open loop, λ = 2.5, no control & 15--17 & cold: 0 of 3 & ≤ 0.632 & R \\
Open loop, λ = 2.73 & 15--19 & cold: 0 of 5 & ≤ 0.451 & R \\
Closed loop, later kernel (the replication's controls) & 15--19 & cold: 5 of 5 & ≥ 0.549 & R \\
Open loop, later kernel & 15--19 & cold: 0 of 5 & ≤ 0.451 & R‡ \\
Held until the previous reply & 15--19 & cold: 5 of 5 & ≥ 0.549 & R \\
\bottomrule\noalign{}
\end{tabular}
\end{table*}

\textbf{It forms.} On five new seeds (15 to 19), each burst run was cold at the end of a 3000 s window while its control, the same schedule without the burst, recovered: 5 of 5 (Table 5). An earlier, shorter matrix on seeds 2 to 6 (1500 s) also ended with every burst run cold and every control warm, but its pre-specified per-span test passed only 2 of 5: seed 2 under one pre-specification, then 1 of 4 under a second, which stopped early for futility (§3.6; Appendix B.2). While cold, the engine worked at the pace of an engine with caching off: its rate of uncached prompt tokens was within 3 \% of the cache-off sweeps' (Appendix C.2; our long version, Appendix C.3).

\textbf{It lasts.} On four more seeds (61, 68, 72, 79), screened before any run, the engine stayed cold for the whole 4500 s after the burst in 4 of 4, while every control stayed warm (Table 5); so did seed 43, which fixed this design. Throughout, the server queue never emptied and the engine completed about 1.75 req/s of the 2.0 planned. Users would have seen this in the last 600 s (Table 6): a median time to first token, from each turn's release, of 159 to 211 s over the five long-window burst runs against 0.10 s in their controls, and no request within the 1 s target (goodput, the requests per second that meet the target, was 0, against 2.0 to 2.1 in the controls). By then the backlog (§3.4) stood at 1532 to 1970 session turns, more context than the pool holds, most not yet sent by the clients. Over the whole run, drain included, each burst run preempted running requests 334 to 346 times, against none in the controls (Appendix B.2 gives the replication's counts).

\begin{table*}[tp]
\leftskip=0pt\rightskip=0pt\parfillskip=0pt plus 1fil\relax
\textbf{Table 6.} What a user would see: median time to first token (s) from each request's release, and goodput (req/s, requests with a first token within 1.0 s), in the 600 s before the burst and the last 600 s of observation; ranges over five seeds per row. Post hoc readouts, not pre-specified. A request with no first token by the run's end counts as infinitely slow. Our long version, Appendix B.7, adds the tails and more settings.
\par\smallskip
\noindent\begin{tabular}{@{}
  >{\raggedright\arraybackslash}p{(\linewidth - 6\tabcolsep) * \real{0.2500}}
  >{\raggedright\arraybackslash}p{(\linewidth - 6\tabcolsep) * \real{0.2500}}
  >{\raggedright\arraybackslash}p{(\linewidth - 6\tabcolsep) * \real{0.2500}}
  >{\raggedright\arraybackslash}p{(\linewidth - 6\tabcolsep) * \real{0.2500}}@{}}
\toprule\noalign{}
\begin{minipage}[b]{\linewidth}\raggedright
Turn release (burst runs unless stated)
\end{minipage} & \begin{minipage}[b]{\linewidth}\raggedright
Median, before the burst
\end{minipage} & \begin{minipage}[b]{\linewidth}\raggedright
Median, last 600 s
\end{minipage} & \begin{minipage}[b]{\linewidth}\raggedright
Goodput, last 600 s
\end{minipage} \\
\midrule\noalign{}
Closed loop, 4500 s window & 0.10 & 159--211 & 0 \\
Closed loop, 4500 s window, controls & 0.10 & 0.10 & 2.0--2.1 \\
Held, 3000 s window & 0.10--0.11 & 104--163 & 0 \\
Open loop, 3000 s window & 0.11 & 0.11 & 1.9--2.2 \\
\bottomrule\noalign{}
\end{tabular}
\end{table*}

\textbf{Finding 3.} \emph{The engine recovered at the original load after a lower load drained the backlog.}

In the drop to λ = 1, 56 \% of the all-miss capacity, the backlog drained between 2380 and 2950 s in. The follow-up hit rate came back within 40 s of the drain in 5 of 5 runs, the five that this reading named in advance (lower bound 0.549), and in 4 of 4 without seed 43, whose run fixed the design (lower bound 0.473). The last 600 s back at λ = 2.0 were recovered, as the controls' were, and no session was refused. We also pre-specified a rival reading: reuse returns before the drain, once the sessions in service fall to the number whose prompts fit in the pool. It held in 0 of 5, but the sessions fell to that number within about three minutes of the drain, so on these runs the two readings predict nearly the same time and the test does not separate them (Appendix B.4). Figure 2 shows seed 61, the lowest-numbered of the four, chosen before the figure was drawn.

\textbf{Compared with the preprints.} Valse and Jannesari's model predicts the drain: their queue empties if and only if arrivals are below the all-miss capacity (their Proposition 1; §2.2). What these runs add is how long the drain took, how soon reuse returned after it, and the return to the original load. As first posted, neither Valse and Jannesari nor Huang and Liu, who lowered the load on hardware without refusing, pausing or holding back sessions, saw the cache re-form while observed (Table 1); Valse and Jannesari's cut went to a nominal 0.85 of the all-miss capacity. Their successor report does see it: hits returned after cuts to 0.80, on vLLM in 4 of 4 runs, and to 0.80 or less on SGLang in every synthetic run (Valse et al.~2026, §3.2, Table 1 and Fig. 2; more in Appendix D). Ours is a further case, at 0.56. The preprints' prompts grew several times longer than ours (Table 1), which implies slower drains.

\textbf{Caveat.} While a backlog exists, admission can keep the pool full whatever the cache does, so these runs do not separate a cold state held by lost reuse from one held by the backlog, nor either from recomputation after preemption (§7, item 5). Loads between the drop's 0.56 of the all-miss capacity and the all-miss capacity were not tested (§7, item 6). A burst with caching off, at 0.44 of the all-miss capacity, drained; at that load it cannot show that the cache is needed for the cold state (Appendix B.4). In every replication and long-window pair the control ran first, and the two runs agree before the burst, with SLO attainment lower in the burst run by less than 0.02 in every pair (our long version, Appendix A.5).

\subsection{4.3 The release rule changed whether our load test saw the failure}

\textbf{Finding 4.} \emph{With the same sessions and the same burst, turns that waited for the reply left the engine cold, and turns sent at their planned time, whatever the reply, did not.}

We reran the replication's five burst runs, with the same seeds and the same burst, under each release rule, and judged every run by one criterion, the turn-release criterion of Table 4 (Table 5):

\begin{itemize}
\tightlist
\item
  \emph{Closed loop} (a turn waits for the previous reply): cold in 5 of 5.
\item
  \emph{Held} (at the planned time, but never before the previous reply): cold in 5 of 5, while their controls stayed warm.
\item
  \emph{Open loop} (at the planned time, whatever the reply): recovered in 5 of 5, with the median time to first token in the last 600 s back at its baseline, 0.11 s (Figure 5; Table 6).
\end{itemize}

Closed and open loop differed the same way on every seed (exact one-sided McNemar test, p = 0.031, pre-specified, the smallest p five pairs allow). The same contrast held when both arms were rerun on the later kernel (the first closed-loop runs had used the earlier one). Open loop also recovered at higher loads: λ = 2.5 (3 of 3) and 2.73 (5 of 5). λ = 2.73 is 0.91 of the open-loop warm capacity (3.0), the same share that λ = 2.0 is of the lowest closed-loop warm capacity measured (2.2); the step to 2.5 was set the same way, when the closed-loop warm capacity then measured was 2.4 (Appendix A.2). At 2.73 each burst run had a warm control. At 2.0 and 2.5 the first open-loop runs had none, because the pre-specification ran a control only after a cold burst run; they are judged against their own baseline. No closed-loop run was made at 2.5 or 2.73: above 2.0 the closed-loop controls did not all stay warm (§4.1).

\begin{figure}[tbp]
\noindent\pandocbounded{\includegraphics[keepaspectratio,alt={Matched arms, seed 15}]{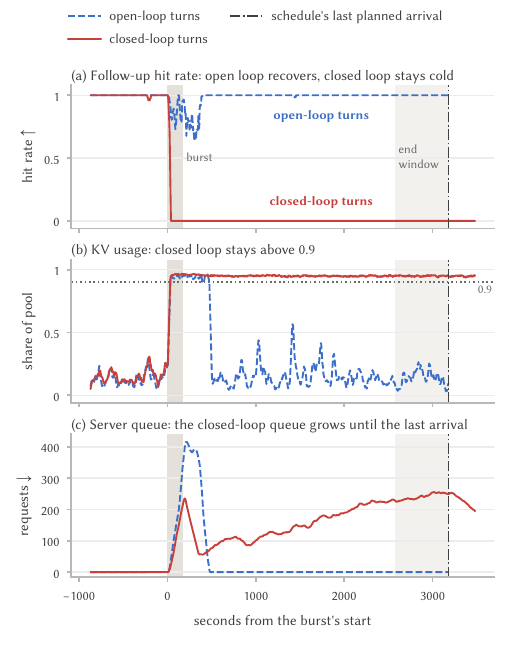}}
\par\smallskip
\leftskip=0pt\rightskip=0pt\parfillskip=0pt plus 1fil\relax
\textbf{Figure 5.} The same sessions and the same burst under two release rules: open-loop turns end back at their baseline, closed-loop turns stay cold. Seed 15, the first of the five seeds, at λ = 2.0 requests per second; dark band: the burst; light band: the end window tested; dash-dot line: the schedule's last planned arrival. Open-loop turns blue and dashed, closed-loop turns red and solid. Panels as in Figure 2. Once the burst's own requests have cleared, the closed-loop queue grows overall until the last arrival.
\end{figure}

\textbf{Why the rule mattered.} The account that fits these runs best, put together after the fact, is in §5.2: the rule changed how long a session's prefix sat idle before its next turn, and in a full pool an idle prefix is soon pushed out (Figure 6). Under the held rule most follow-up turns (87 to 88 \%) went out the moment the previous reply ended, with no think gap, and still reused nothing.

Open-loop turns also had an advantage that no agent has. Our schedule spaces a session's turns by think time alone (§3.2), so a follow-up turn can be served while the previous one is still running, and find its prefix in use. At λ = 2.0, 0.39 to 0.42 of follow-up turns had their first token before the previous turn ended, before the burst, and 0.88 to 0.96 in the first 300 s after it; in those 300 s the turns that did not overlap reused only 0.21 to 0.71 of their prefix. Before the burst the overlap comes from the synthetic schedule, which leaves no time for reading a reply; after it, the rise comes from the engine running behind schedule.

So, on these runs, waiting for the reply was enough for the cold state. We cannot show that it is necessary: no run removed the overlap while keeping open release, or replayed recorded timestamps, so how much of the open-loop recovery the overlap explains is not known (§7, item 3).

\textbf{Sessions in service do not decide it.} After the burst, open-loop sessions in service peaked at 48 to 64 at λ = 2.0 and up to 109 at 2.73 without the engine going cold, though the pool holds the prompts, without their output, of only 24.4 to 31.5 sessions (96,656 / 3968 and 96,656 / 3072). So the number of sessions in service does not predict the outcome across release rules.

\subsection{4.4 Session caps are consistent with the loop but do not test it}

A cap at each seed's no-burst peak (25 to 29 sessions, inside the range whose prompts fit in the pool) left no seed cold (0 of 5), and a cap of 40, above that range, left 2 of 3 cold; but the first cap also left fewer requests outstanding when the burst ended (24 to 29, against 43 to 64), so a smaller effective burst explains the 0 of 5 as well as the cap does (Table 11, Appendix B.5). A pausing cap of 22, under which a session gives up its slot between turns, engaged inside the cold state, brought reuse back to the admitted sessions before the backlog drained in 3 of 3 seeds, counted after the fact, but within the pre-specified 240 s in only 1 of 3. Under the cap of 40, turns with think gaps of 5 to 25 s reused 0.000--0.003 of their prefix, against 0.25--0.28 for gaps under 1 s. Valse and Jannesari (2026) and Huang and Liu (2026) already report that caps which pause or park sessions end an established cold state (Table 1).

\section{5 Discussion}

\subsection{5.1 What kind of state it is}

The state depends on history: at λ = 2.0 the same schedule left the engine warm without the burst and cold with it, and the cold state outlasted the 4500 s window and ended once the load was lowered. That meets Bronson et al.'s definition of a metastable failure (2021, §1), which is the definition the title uses. Of our own six conditions, which are stricter and were fixed in advance, five held. Condition 4's order clause failed on two counts: a burst upsets its onset order by itself (15 of 16 runs), and the cold state exceeded its preemption limit (Appendix C.1). The state is not a second steady state, though. At a \emph{bistable} load a system settles in one of two states, here warm with a short queue or cold with a long but steady one; our backlog keeps growing, so the cold state is overload at about the all-miss capacity.

Once reuse is gone, falling further behind follows from λ \textgreater{} c\textsubscript{miss} alone. What the runs add is that reuse did not come back: every 300 s span after the burst's own requests had left the engine still showed reuse lost, prompts recomputed, a large running batch and a full pool (Appendix C.1). Plain overload would show the same signals, so this is consistent with the loop but does not show it. Reuse can return while a backlog remains: under the pausing cap it returned to the admitted sessions before the drain in 3 of 3 seeds (a total read afterwards; §4.4). §5.2 gives the account that fits best.

\subsection{5.2 What keeps the engine cold}

No run isolates the cause. The account that fits best, put together after the fact and not tested as a model, runs through the free part of the pool. It borrows the idea of the characteristic-time model of a least-recently-used cache (Che et al.~2002; Fricker et al.~2012): an idle entry survives for about a fixed time, set by how fast new entries arrive and how much room is free.

In the cold state running requests fill about 95 \% of the pool, leaving about 4,800 tokens for cached prefixes, and the engine allocates about 5,300 new tokens per second. An idle prefix is therefore pushed out within about 0.9 s, the free pool's \emph{turnover time} of Appendix C.2 (4,800 / 5,300). Valse and Jannesari (2026, §3; their App. E.9 and Table 10) use a related ratio, a session's gap between turns over the time the engine takes to rewrite its whole pool. Dai et al.~(2026, §5.4) reconstruct the characteristic time from their runs; it predicted whether a returning turn hits for 96 to 100 \% of turns, a more direct check than ours. A follow-up turn waits far longer. Its think gap alone averages 5 s, and under closed-loop and held release it also waits behind the backlog in the server queue. The release rule acts through this idle time (Figure 6). In the open-loop and cap-40 runs, turns idle for under half a turnover time reused nearly all of their prefix, and turns idle for more than two reused almost none. Between half a turnover time and two, the fall-off is measured mainly on the three cap-40 runs. After the burst, every closed-loop follow-up turn had been idle for at least eight turnover times. Held turns that went out the moment the previous reply ended still waited behind the backlog in the server queue. Each miss makes its request longer, which keeps the pool full and the turnover fast. Closed-loop sessions also pile up, since each second of response time lengthens a session's stay once per turn. In the last 600 s of the window, 218 to 320 sessions were in service under closed-loop release at λ = 2.0, against 9 to 11 under open-loop release (our long version, Appendix C.4).

\begin{figure}[tbp]
\noindent\pandocbounded{\includegraphics[keepaspectratio,alt={Follow-up hit rate against idle time}]{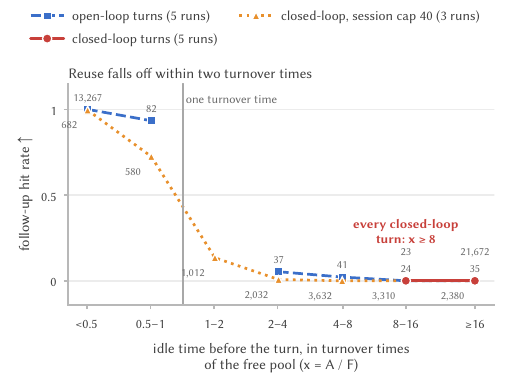}}
\par\smallskip
\leftskip=0pt\rightskip=0pt\parfillskip=0pt plus 1fil\relax
\textbf{Figure 6.} A follow-up turn reused its prefix when the prefix had been idle for well under one turnover time of the free pool, and almost nothing beyond two; every closed-loop turn sat beyond eight. Follow-up turns after the burst at λ = 2.0, pooled per arm: closed-loop (red, 5 runs), open-loop (blue, 5 runs) and the cap of 40 (orange, 3 runs). x: the prefix's idle time in turnover times of the free pool, x = A / F on the axis, with A the tokens the engine newly allocated from the previous turn's end to this turn's first token and F the free pool, in tokens, at the previous turn's end. The number beside each point is its bucket's turn count. Buckets with fewer than 20 turns are not drawn, and a line breaks where a bucket is not drawn. The open-loop buckets from 0.5 to 8 are small, and its 18 turns at 1 to 2 are not drawn, so from one to two turnover times the fall-off is drawn by the cap-40 runs alone. Not drawn either: open-loop turns whose prefix was still in use (12,887 of 27,177, 47 \%), which reused all of it, and 786 whose idle time could not be scaled to turnover times, because counter timing gave a negative allocation.
\end{figure}

Three observations fit this account. Open-loop turns kept their reuse where they overlapped the previous turn, and reused less of it where they did not (§4.3). Every exit from the cold state came with the pool far from full. When the backlog drained at λ = 1, reuse returned within 40 s of the drain, with the server queue at most 0.02 requests and KV usage 0.07 to 0.20. Under the pausing cap of 22, it returned at a KV usage of 0.52 to 0.57. Under the cap of 40 the backlog waited at the cap rather than in the server queue, yet turns with think gaps of 5 to 25 s still reused almost nothing (§4.4; Appendix B.4). A long wait in the server queue is therefore not needed for the misses.

\emph{Untested.} No run varies the queue wait, the think gap or the pool's free share on its own, or holds the backlog fixed while changing the cache (§4.4, §7). A pre-specified test would vary the think gap on a warm engine so that idle times fall near 0.5, 1, 2 and 4 turnover times, with the hit rate expected in each stated before the runs.

\subsection{5.3 What a load test sees}

Most of the load generators we surveyed that send multi-turn sessions release a turn after the previous reply, as the first three preprints' clients do (Table 12, Appendix B.6), and AIPerf's timestamped trace replay holds it until that reply; the failure appeared here under both rules (§4.3). Open-loop release appears only in a few modes.

A note on names: AIPerf calls its default trace replay ``open-loop replay'', but it fires a turn at the later of its recorded time and the previous turn's completion, which is our held rule. Its \texttt{-\/-no-open-loop-replay} (Baseten loader) is our closed rule. Its \texttt{-\/-open-loop-strict} is our open rule on recorded times, but it sends each trace row as its own single-turn session. We read the default and both flags from its code at commit d3ffc40 (Table 12; NVIDIA AIPerf documentation). A test described as ``open loop'' may therefore still wait for replies.

\subsection{5.4 Recommendations for load tests}

These rest on one configuration (§7) and on the open--closed distinction cited in §6. Passing them does not show that a deployment is safe, and the first costs GPU time: each run of a long-window pair here took about 4.5 hours (16,080 s).

\begin{enumerate}
\def\labelenumi{\arabic{enumi}.}
\tightlist
\item
  Include a burst-and-recovery run whose turns wait for replies, closed loop or held, beside a no-burst control on the same schedule, and observe for far longer than the burst. Here a 180 s burst left a state that outlasted 4500 s (§4.2). A run with open-loop release does not stand in for it.
\item
  Report the turn-release rule with every result: whether a follow-up turn waits for the previous reply, and from what its think time is measured. Here that one setting changed whether the failure appeared (§4.3). Name the rule rather than the word: a mode called open loop may still wait for replies (§5.3).
\item
  Report the sessions in service and the backlog, not only the request rate. Latency measured from each turn's release leaves out turns not yet released, which here were most of the cold runs' backlog (§3.4, §4.2). The sessions in service show the closed-loop pile-up (§5.2), though across release rules their number did not predict whether the engine went cold (§4.3). Where sessions share a system prompt, any hit rate that counts that prompt stays above zero even in the cold state (§3.2); report the reuse of each session's own context, the tokens beyond the shared prompt.
\end{enumerate}

\section{6 Related work}

\textbf{Thrashing and bistable loads.} The closest earlier case is paging in operating systems: when the \emph{working sets} of all running programs no longer fit in memory, the programs keep evicting each other's pages and throughput collapses, a state called \emph{thrashing}; running a program only when its working set fits prevents it (Denning 1968a, 1968b). Courtois (1975, §4.5--4.6) analyses the same loop: the system can have two stable operating points, one fast and one congested, and a bound on the jobs in memory ``acts as a barrier against this avalanche-like effect''. Two such points are also known in random-access radio channels (Carleial and Hellman 1975) and telephone networks (Gibbens, Hunt and Kelly 1990). When the number of users is unbounded, though, the congested point is not a steady state: the backlog keeps growing (Kleinrock and Lam 1975). Our sessions arrive without bound, which is why §5.1 treats the cold state as overload.

\textbf{Models of metastable failures.} Huang et al.~(2022) find metastable failures in incident reports and reproduce three loops, one through a look-aside cache; Farahbakhsh et al.~(2025) give a definition and a model. In the loops that later models describe, the bad state adds requests, each retry costing the same to serve (Habibi et al.~2024; Isaacs et al.~2025; Alvaro et al.~2025, §3.4). In ours the number of requests stays the same while each one costs more, by more the longer the prefix lost, and the cache itself shrinks as load grows (§2.1). Huang et al.~(2022, §3.3) list a higher cost per request as a possible sustaining effect, but as we read them none of these models ties the cost to the length of the lost prefix or lets the cache shrink with load. Two models written for agent serving go further: Lu et al.'s fluid model (2026, §5.1) does the first, with a fixed cache, and in Valse et al.'s queueing model (2026, §4, Definition 1) each turn has its own miss cost and running requests evict idle prefixes from one shared pool. The cache loops in earlier metastability work also need timeouts (Bronson et al.~2021, §2.2; Huang et al.~2022, §5.3; Farahbakhsh et al.~2026, App. B); ours ran with none.

\textbf{Models of the KV pool and the cache.} Queueing models of the KV pool ask whether the engine keeps up; none keeps state that later requests reuse (Ao et al.~2025; Nie et al.~2026, §3; Ao et al.~2026, §2.2). Ao et al.~(2026) find that it can fall behind even below its nominal throughput, in a cycle of evictions that persists, but do not test whether a temporary push starts that cycle at a load the engine otherwise sustains. They also show that preemption alone can cost up to half of throughput, an alternative explanation for the cold state. Models of least-recently-used caches predict the hit rate from the cache size (Che et al.~2002; Fricker et al.~2012), also for multi-turn sessions (Yao et al.~2026), and Li et al.~(2026) estimate the size a workload needs; all take that size as fixed, where vLLM's changes with load (§2.1). Yao et al.~also take the times between a conversation's prompts as independent of its replies (version 1, their Assumption B.4); as we read it, that is our open-loop rule, the one under which no run went cold (§4.3). Huang and Liu (2026, §7) note that this excludes ``the latency feedback that sustains the degraded regime''. We tested no other eviction policy; in trace simulation least-recently-used is hard to beat for prefix reuse (Liu et al.~2026), though on one production trace at a tight budget it recomputes about twice what a clairvoyant policy would (Arya et al.~2026).

\textbf{Systems that protect the cache.} Earlier systems keep a conversation's KV state across turns or tool calls, partly in host memory (InferCept, Abhyankar et al.~2024; CachedAttention, Gao et al.~2024; Pensieve, Yu et al.~2025); recent ones protect cached prefixes under memory pressure, mostly for agents (Pan et al.~2025; Li et al.~2025; Kang et al.~2026; Tiwari et al.~2026; Xie et al.~2026; Fan et al.~2026). SALT (Dai et al.~2026) reports this collapse on vLLM and prevents it by rejecting new sessions at their first request. AgentKV (Anonymous 2026) admits agent instances predictively to prevent this collapse, and CONCUR (Chen et al.~2026) reports it in offline batches of agents but is evaluated only while the load stays high. KAIROS (Yuan et al.~2026, §3.4, §6.2.4), VAMP (Kim et al.~2026) and MISA-T (Hong et al.~2026) observed the loop as concurrency rose, but none tested whether the state persists once the trigger is removed; KAIROS asserts that it does. He (2026) reports thrashing on vLLM for robot-agent sessions, relieved by a cap on active episodes; in both of its runs where the overload was withdrawn the hit rate recovered, so that state did not outlast its trigger.

\textbf{Load testing of LLM serving.} Open and closed load generators can give different results for the same system (Schroeder et al.~2006). By their rule of thumb, a partly open system like ours behaves like an open one at up to five requests per session and like a closed one at ten or more (principle vii); our eight turns lie between. Most multi-turn generators for LLM serving release a session's next turn after the previous reply (§5.3, Table 12). Runtime rankings in a prefix-caching benchmark change with the arrival pattern (Shewale et al.~2026); here the release rule decided whether this failure was seen (§4.3). In real-time speech serving, where each session's state is pinned and never evicted, Meng and Li (2026) report the opposite dependence: a stalled engine never recovers because audio keeps arriving open-loop.

\section{7 Limitations}

\begin{enumerate}
\def\labelenumi{\arabic{enumi}.}
\tightlist
\item
  \textbf{One configuration.} One model, one GPU, one engine version and one replica; nothing here is a statement about other engines, models or cards. Huang and Liu found SGLang more tolerant than vLLM of a small burst, though larger bursts collapsed it too (their §3). The capacities depend on the pool and the token budget: at \texttt{-\/-max-\allowbreak{}num-\allowbreak{}batched-\allowbreak{}tokens} 8192 the load ratio falls to 1.04 (Appendix B.1). There were no retries, timeouts or gateway, by design. At the end of the long windows of seeds 61, 68, 72 and 79, turns were released on average 677 to 883 s after their planned time. In the five long-window burst runs the longest wait from a turn's release to the end of its reply was 195 to 244 s, so a client with a shorter timeout would have given up on some requests; persistence under clients that time out or retry is untested. The 350 W power limit was needed because thermal slowdown invalidated cache-off measurements at the default; its effect on the capacities is not tested.
\item
  \textbf{One workload, mostly one load.} Sessions are synthetic: random token ids, a fixed 8 turns and 128-token output, 5 s mean think gaps, and no prefix shared between sessions. The prompt holds a stand-in for each reply, so a hit recomputes it; reusing the generated reply would raise §3.2's prefill ratio from 6.2 to 8.0 (24,576 / (2176 + 7 × 128)). Every burst result in Tables 5 and 11 ran at λ = 2.0, except the open-loop arms at 2.5 and 2.73. Those at λ = 2.0 rest on schedules with no planned 120 s peak of 3.2 req/s or more, and the long-window seeds also passed a planned-load screen that most schedules fail (§3.6). The trigger is one burst shape, chosen to fill the pool; counted as all-miss work, it is smaller than the bursts of Valse and Jannesari and of Huang and Liu (Appendix D). The configuration itself was chosen after 30 trigger runs on earlier setups had produced no cold run (Appendix A.2), a choice that the pre-specification of single tests does not cover.
\item
  \textbf{Open release on a synthetic schedule.} How much of the open-loop recovery the overlap of turns explains is not known (§4.3). The first open-loop runs at λ = 2.0 and 2.5 had no control of their own (Table 3). No recorded trace was replayed and no load-testing tool was run.
\item
  \textbf{Few seeds.} One to five seeds per cell, with a single control run per pair. The closed-loop capacities rest on two schedules, and the open-loop cache-off sweep and the wipe run on one each (§4.1, Appendix B.4). The surge test ran at λ = 2.2 only (Appendix B.3).
\item
  \textbf{The cause is not isolated.} The cap at each seed's control peak also left fewer requests outstanding when the burst ended, so a smaller effective burst explains those runs as well. The cap of 40 does not separate eviction of idle prefixes from the pool filling, and the pausing cap shortened the backlog as it cut the batch (§4.4, Appendix B.5). While a backlog exists, no run separates a cold state held by lost reuse from one held by the backlog, or either from recomputation after preemption (§4.2), and the turnover account of §5.2 was put together after the fact. The engine's KV watermark, active-sequence bound and queue limit were not tested.
\item
  \textbf{Window.} At λ = 2.0 the cold state was watched for 4500 s; one that would end by itself later is not distinguished from one that never would. Drops to loads between 0.56 of the all-miss capacity and the all-miss capacity were not tested.
\item
  \textbf{Run environment.} The caps engaged from the start, the closed-loop repeat and the first open-loop runs are compared with replication runs from the earlier kernel; the turn-release contrast was therefore repeated with both arms on the later one (Appendix A.1). The host is shared. In a survey made on 17 November, no foreign GPU process was listed at the start (122 runs) or the end (120 runs) of any run that recorded the list; later runs, four of the five long-window pairs among them, were not surveyed, and a process that started and ended inside a run cannot be ruled out. In every replication and long-window pair the control ran first (our long version, Appendix A.5).
\item
  \textbf{Forking paths.} The whole-window test was written after the earlier matrix was seen (§3.6). Of 30 outcomes given probabilities in advance, the one we rated most likely occurred in 21; we had rated the replication's 5 of 5 at 0.033. The token-work comparison and the presence of the loop's links (Appendix C.1, C.2) used runs whose summaries had already been reported, with thresholds fixed before the judged statistic was computed; on the replication's runs they are retrospective by design. A count over ten seeds, pre-specified after their runs, passed 10 of 10 as recorded and 8 of 10 with the requests unserved at the cut counted as slow, but 0 of 10 with them counted as fast, and so 0 of 10 under its own rule, which required the same outcome both ways (our long version, Appendix A.4). Two thresholds of the earlier matrix stayed as pre-specified although the data came close: a burst run's baseline SLO attainment of 0.978 against the limit of 0.98, and a cold run whose completion-rate deficit missed its threshold by 0.007 req/s.
\end{enumerate}

\section{8 Conclusion}

We asked whether a burst can trap vLLM's prefix cache when prompts are short, and whether the trap ends once the load falls. A burst can trap the cache even when prompts are short. The trap ended once the load fell. At 1.11 times the all-miss capacity, a 180 s burst left the engine cold for the whole 4500 s window on 4 of 4 pre-screened schedules, beside warm controls. Lowering the load drained the backlog, the cache returned, and the original load then ran normally, with no session refused, paused or held back (§4.2). Whether we saw the trap depended on how turns were released: turns that waited for the reply stayed cold in 5 of 5 seeds, and turns sent on a fixed schedule recovered in 5 of 5, though how much of that the schedule's own overlap explains is not known (§4.3). Load tests of agent serving should include a burst-and-recovery run whose turns wait for replies, and say how they release turns (§5.4). These results come from one model, one GPU and synthetic sessions. They show that the trap can form with short prompts, not that it usually does, and they do not isolate its cause (§7).

\section*{Acknowledgments}
The authors thank Dr Uluk Rasulov for providing the infrastructure resources used in this study.

\nocite{huang2026,lu2026,valse2026,valse2026b,dai2026salt,yuan2026kairos,meng2026metronome,kim2026vamp,hong2026misat,schroeder2006,bronson2021,farahbakhsh2025,farahbakhsh2026,huang2022,alvaro2025,carleial1975,courtois1975,kleinrock1975,gibbens1990,denning1968a,denning1968b,habibi2024,isaacs2025,kwon2023,ao2025,ao2026,nie2026,zheng2024,che2002,fricker2012,yao2026,li2026workingset,vllm,aiperf,abhyankar2024infercept,gao2024cachedattention,yu2025pensieve,pan2025kvflow,li2025continuum,kang2026thunderagent,tiwari2026cachewise,xie2026peek,chen2026concur,he2026fleets,upadhyaya2026llmrunner,pan2026agentreplay,liu2026fancy,fan2026penelope,shewale2026prefixbench,arya2026residency,agentkv2026}
\bibliographystyle{ACM-Reference-Format}
\bibliography{references}

\label{appstart}\appendix

\FloatBarrier
\section{Appendix A. Setup, validity checks and seed selection}

\subsection{A.1 Hardware, software and the server}

Table 2 (§3.1) gives the setup of the main-text runs; Table 8 and Appendix B name the runs that changed a setting. Every run shared the stack in Table 7, apart from one operating-system update:

\begin{table*}[tp]
\leftskip=0pt\rightskip=0pt\parfillskip=0pt plus 1fil\relax
\textbf{Table 7.} The software and hardware stack beyond Table 2.
\par\smallskip
\noindent\begin{tabular}{@{}
  >{\raggedright\arraybackslash}p{(\linewidth - 2\tabcolsep) * \real{0.2195}}
  >{\raggedright\arraybackslash}p{(\linewidth - 2\tabcolsep) * \real{0.7805}}@{}}
\toprule\noalign{}
\begin{minipage}[b]{\linewidth}\raggedright
Component
\end{minipage} & \begin{minipage}[b]{\linewidth}\raggedright
Value
\end{minipage} \\
\midrule\noalign{}
Host & Ubuntu 24.04 virtual machine, 8 cores, 31 GB; server on cores 0--5, load generator on 6, recorder on 7 \\
Software & torch 2.13.0 (CUDA 13.0), pinned in the lock file with vLLM; FlashInfer 0.7.0.post1; Python 3.12.13 \\
Driver & NVIDIA 595.99.02, recorded in every run \\
Model & Qwen/Qwen3-4B, the cache's only snapshot (1cfa9a720891\ldots, full hash in the artifact); no run pins a revision \\
\bottomrule\noalign{}
\end{tabular}
\end{table*}

The 350 W power limit was set by hand after each reboot, and the KV pool size was checked in every run's server log. The burst runs and their controls ran in vLLM's development mode, which the cache-reset endpoint needs; the capacity sweeps did not. In one pair of runs at each of two loads, the mode changed the saturated cache-off throughput by at most 0.7 \%; its effect with caching on was not measured. Two flags add reporting only: \texttt{-\/-kv-cache-metrics} and \texttt{-\/-enable-prompt-tokens-details}.

On 2026-11-13 an automatic update installed a new libc6 build and kernel 6.8.0-149 (from 147); the new kernel loaded at a reboot two days later. Every run up to 14 November ran on the earlier kernel: the earlier setups, the first capacity sweeps, the open-loop pair at λ = 2.4, the earlier matrix and the replication, which also spans the two libc builds. Every later run ran on the new one. vLLM, PyTorch, CUDA and the GPU driver did not change. The turn-release test was repeated with both arms on the later kernel: closed loop cold and open loop recovered in 5 of 5 each, by the turn-release criterion (Table 5). The all-miss capacity re-measured there by the same rule was 0.5 \% lower (1 − 1.789 / 1.798; Table 9).

\subsection{A.2 Setup choices and earlier setups}

The setup was chosen so that a cold state could exist at all (Table 8).

\begin{table*}[tp]
\leftskip=0pt\rightskip=0pt\parfillskip=0pt plus 1fil\relax
\textbf{Table 8.} The setup's choices and the reason for each.
\par\smallskip
\noindent\begin{tabular}{@{}
  >{\raggedright\arraybackslash}p{(\linewidth - 2\tabcolsep) * \real{0.2558}}
  >{\raggedright\arraybackslash}p{(\linewidth - 2\tabcolsep) * \real{0.7442}}@{}}
\toprule\noalign{}
\begin{minipage}[b]{\linewidth}\raggedright
Choice
\end{minipage} & \begin{minipage}[b]{\linewidth}\raggedright
Reason
\end{minipage} \\
\midrule\noalign{}
2048-token system prompt & With a 512-token prompt, an engine in deep overload still completed 0.884 of its best rate, so no tested load was clearly above the all-miss capacity. With 2048 tokens and open-loop turns, turning the cache off cuts the best rate by 0.585. \\
350 W power limit & At the default 420 W, thermal slowdown invalidated every cache-off measurement. \\
9000 s drop to λ = 1 & At λ = 2.2, 1800 s did not empty the queue left after a burst. \\
Open loop at λ = 2.5 and 2.73 & Each puts open loop at the share of its warm capacity (3.0) that λ = 2.0 is of a closed-loop one: 2.5 / 3.0 = 2.0 / 2.4, the value measured when 2.5 was set, and 2.73 / 3.0 = 2.0 / 2.2, the lowest value measured. \\
Pausing cap of 22 & The most sessions whose longest prompt fits in the pool with 256 tokens to spare for each (96,656 / (3,968 + 256) = 22.9). \\
\bottomrule\noalign{}
\end{tabular}
\end{table*}

In three earlier setups, no trigger run was cold: 0 of 3 in each of 10 cells, 30 runs in all; each cell's one-sided 95 \% upper bound is 0.63. All three used a 512-token system prompt, open-loop turns and the default 420 W limit; they differed in the pool and the mean think gap. In the first the tested loads lay at or below the all-miss capacity, so a cold state probably could not last there; the other two setups' all-miss capacities were not measured. These runs are therefore not evidence about turn release.

\subsection{A.3 Validity checks and seed selection}

A run counts only if every automatic check passes: a 99th-percentile client send lag of at most 50 ms; no client errors, and client and server request counts that agree; no gaps in the metrics record, and the realised arrival rate within tolerance; no hardware throttling, at most 5 \% of samples in thermal slowdown, and an SM-clock coefficient of variation of at most 5 \%; and the 350 W limit in every sample, the KV pool at 96,656 tokens, a clean source tree, and the trigger delivered as specified.

\textbf{Seeds.} The replication took the first five unused seeds, fixed before their schedules were computed, without a screen; their highest planned 120 s peak is 3.09 req/s, and seeds 18 and 19 plan 2.2 req/s over their baseline. The long-window seeds were screened on their planned schedules before any run, in seed order: a planned load within 5 \% of λ in the windows tested, no 120 s peak of 3.2 req/s or more, and a drop long enough for the predicted drain. Seed 43 was taken after seeds 40, 41 and 42 failed the planned-load window. For the other four, 38 unused seeds were examined: 34 failed, 33 on the planned load alone and seed 74 on both the planned load and the peak, and the four that passed are 61, 68, 72 and 79. The budget-8192 seeds (Appendix B.2) were screened too: no planned 120 s peak of 3.1 req/s or more.

From the schedules alone, over 2000 fresh schedules at λ = 2.0, a planned 120 s peak of 3.2 req/s or more falls within a 4080 s run in 0.081 of them, and within 15,000 s in 0.30. A run of the replication's length therefore avoids such a peak in 92 \% of schedules (1 − 0.081), and a long-window run, which spends 7,080 s of its 16,080 s at λ = 2.0, in 70 to 92 \% (1 − 0.30). One control at λ = 2.0 is shown warm through a higher peak: the earlier matrix's seed 4, at 3.217 req/s.

\textbf{Workload and latency details.} Token ids are drawn at random from {[}1000, 150000) for each session and each burst request, so no two share a prefix, and the model's output is not fed back: the prompt holds a stand-in for each reply. The server reported 128 output tokens for every completed request. TTFT is read on the client's monotonic clock, up to the first streamed chunk that carries a choice, and includes the client's send delay. Timing every turn from the synthetic schedule instead would measure the schedule's drift, not the engine: closed-loop sessions fall behind it even on a healthy engine (medians of 8.3 to 9.5 s in the controls). In the runs of Tables 5 and 11 the send lag stayed at or under 0.009 s at the 99th percentile in every span, and no request was sent more than 0.386 s late.

\subsection{A.4 The artifact}

The code, configurations, analysis, tests and run data were released (§1, §3.6). Every run folder holds its resolved configuration, the schedule written before the run, the per-request client log, the server metrics scraped each second, GPU samples, the server log, the environment and, in all but seven folders, the automatic validity checks. The run folders, valid and invalid alike, were released as a separate dataset: 352 folders, about 55 GB unpacked, published as compressed archives of 4.2 GB.

\textbf{Reproducing the results.} A run is one command on the GPU machine, \texttt{uv\ run\ python\ -m\ harness.run\ configs/\textless{}name\textgreater{}.yaml}, which starts the server, writes the schedule, sends it, records the run and checks it; the replication's burst run on seed 15, for example, is \texttt{burst\_\allowbreak{}l1pl350cl\_\allowbreak{}r2.0\_\allowbreak{}w3000\_\allowbreak{}s15.\allowbreak{}yaml}. The 352 folders took 271 hours, 260 of them in valid runs. Everything after the runs needs no GPU: the artifact gives the commands for the tables and figures, the provenance file names the function and the runs behind the other numbers, and the tests (\texttt{uv\ run\ pytest}) run against a simulated server.

\textbf{The long version.} The full appendices, with the results that this version only summarizes, are in the long version of this paper (§1), cited here by its own section numbers.

The repository is \url{https://github.com/chalshik/aftershock} and the dataset is \url{https://doi.org/10.5281/zenodo.24478010}. The text cites the repository at commit 9ea61b2. Its docs, whose table and appendix numbers follow an earlier version of this paper, hold the provenance file, the map from the experiment names used here to their registration ids, the pre-specified probability of each outcome, and the run-folder procedures. The repository also holds an index compiled from the log, one card per pre-specification with its question, runs, outcome rule, prediction, review and result (§3.6).

\FloatBarrier
\section{Appendix B. Additional results}

\subsection{B.1 The capacities}

The two capacities that bound the vulnerable range move with the schedule and the token budget (Table 9; §4.1). The all-miss capacity is the mean completion rate of the saturated caching-off runs: those with the pool nearly full (mean KV usage at least 0.85) and completions below 0.95 of the planned rate. The warm capacity is the highest swept rate at which a caching-on run keeps up: it completes at least 0.95 of the requests planned per second, and its server queue grows by at most 0.01 requests per second (the keep-up rule). Every sweep was pre-specified before its runs and rests on one seed; the fourth row re-reads the first row's cache-off runs at two rates.

\begin{table*}[tp]
\leftskip=0pt\rightskip=0pt\parfillskip=0pt plus 1fil\relax
\textbf{Table 9.} All-miss and warm capacity by sweep, closed-loop turns unless stated, one 900 s run per rate: three 8-turn sweeps on two seeds (the third at budgets 2048 and 8192), the first sweep re-read over 2.5 and 3.0 req/s, and the open-loop sweep.
\par\smallskip
\noindent\begin{tabular}{@{}
  >{\raggedright\arraybackslash}p{(\linewidth - 4\tabcolsep) * \real{0.4048}}
  >{\raggedright\arraybackslash}p{(\linewidth - 4\tabcolsep) * \real{0.3333}}
  >{\raggedright\arraybackslash}p{(\linewidth - 4\tabcolsep) * \real{0.2619}}@{}}
\toprule\noalign{}
\begin{minipage}[b]{\linewidth}\raggedright
Sweep
\end{minipage} & \begin{minipage}[b]{\linewidth}\raggedright
All-miss capacity (req/s)
\end{minipage} & \begin{minipage}[b]{\linewidth}\raggedright
Warm capacity (req/s)
\end{minipage} \\
\midrule\noalign{}
8 turns, budget 2048, seed 0 & 1.798 & 2.4 \\
8 turns, budget 2048, seed 1 & 1.799 & 2.8 \\
8 turns, both budgets on one day, budget 2048 / 8192, seed 0 & 1.789 / 1.931 & 2.2 / 2.4 \\
8 turns, seed 0, the first row's runs averaged over 2.5 and 3.0 req/s & 1.758 & 2.4 \\
Open-loop turns, 8 turns, budget 2048, one seed & 1.681 & 3.0 \\
\bottomrule\noalign{}
\end{tabular}
\end{table*}

The all-miss capacity is a mean over the saturated rates, not a constant of the server: throughput rises by 0.084 req/s per req/s of load (n = 4). At λ = 2.0 itself the cache-off engine completed 1.71 req/s, against which the load ratio is 1.17 (2.0 / 1.706); that run's pool was not nearly full, so it does not enter the capacity. The cold burst runs completed about 1.75 req/s, between the two.

The closed-loop warm capacity depends on where a schedule puts a surge and is not shown to be a sustained capacity. On seed 0, at 2.6 to 3.0 req/s, the engine ran warm for 368 to 602 s after warm-up and then went cold. The two sweeps on that seed differ at the margin: in the second, the run at 2.4 completed 94.97 \% of the planned load, under the 95 \% required.

Budget 8192 is vLLM's default on cards of 70 GiB or more other than the A100 (2048 here). There the all-miss capacity rose 7.9 \%, so λ = 2.0 is only 1.04 times it, below the margin of 1.05 that the sweep's pre-specification required. The burst test at budget 8192 therefore ran at λ = 2.2, 1.14 times it (Table 10).

\subsection{B.2 Other loads and the earlier matrix}

At λ = 2.0 all sixteen closed-loop controls ended recovered; above it they do not all stay warm. At λ = 2.4 only 2 of 5 did, and at λ = 2.2 one went cold by itself after a surge in its own schedule (seed 14, not in Table 10; our long version, Appendix B.4). At other loads and budgets the burst also left the engine cold (Table 10), but where some controls went cold too, §3.6's rule leaves the cell untested: at λ = 2.4 overload explains the cold runs as well as the burst does. Every cell was pre-specified before its runs.

\begin{table*}[tp]
\leftskip=0pt\rightskip=0pt\parfillskip=0pt plus 1fil\relax
\textbf{Table 10.} Burst runs at other loads, budgets and release rules, and the earlier matrix at λ = 2.0. ``Burst run cold'' gives the state at the end of the window, whether or not the baseline check passed; ``cold beside a warm control'' counts only seeds whose two runs both passed it and whose control stayed warm.
\par\smallskip
\noindent\begin{tabular}{@{}
  >{\raggedright\arraybackslash}p{(\linewidth - 8\tabcolsep) * \real{0.4321}}
  >{\raggedright\arraybackslash}p{(\linewidth - 8\tabcolsep) * \real{0.0741}}
  >{\raggedright\arraybackslash}p{(\linewidth - 8\tabcolsep) * \real{0.0988}}
  >{\raggedright\arraybackslash}p{(\linewidth - 8\tabcolsep) * \real{0.0988}}
  >{\raggedright\arraybackslash}p{(\linewidth - 8\tabcolsep) * \real{0.2963}}@{}}
\toprule\noalign{}
\begin{minipage}[b]{\linewidth}\raggedright
Cell
\end{minipage} & \begin{minipage}[b]{\linewidth}\raggedright
Seeds
\end{minipage} & \begin{minipage}[b]{\linewidth}\raggedright
Burst run cold
\end{minipage} & \begin{minipage}[b]{\linewidth}\raggedright
Control stayed warm
\end{minipage} & \begin{minipage}[b]{\linewidth}\raggedright
Bound
\end{minipage} \\
\midrule\noalign{}
λ = 2.4, closed loop & 1 & 1 of 1 & 1 of 1 & --- \\
λ = 2.4, closed loop & 2--6 & 5 of 5 & 2 of 5 & 2 of 5 cold beside a warm control, 0.076 to 0.811 \\
λ = 2.4, open loop & 1 & 0 of 1 & 1 of 1 & --- \\
λ = 2.2, closed loop & 2 & 1 of 1 & 1 of 1 & --- \\
λ = 2.2, closed loop, 4500 s window & 12 & 1 of 1 & --- & --- \\
λ = 2.0, the earlier matrix & 2 & 1 of 1 & 1 of 1 & --- \\
λ = 2.0, the earlier matrix & 3--6 & 4 of 4 & 4 of 4 & per-span test passed 1 of 4; stopped after four seeds, when 3 of 5 was out of reach \\
λ = 2.2, budget 8192 & 1002, 1004, 1007--1009 & 5 of 5 & 4 of 5 & 3 of 5 cold beside a warm control, 0.189 to 0.924 \\
\bottomrule\noalign{}
\end{tabular}
\end{table*}

The earlier matrix's two pre-specifications differ and the second stopped early, so its pooled count carries no bound. Three of its seeds did not pass the per-span test: two failed only on a quiet span, planned at or below the cold completion rate, where the engine completed what was offered, and seed 5 missed the baseline check, with an SLO attainment of 0.978 against 0.98. At budget 8192 seed 1002 went cold in both runs about 250 s in, before the burst and while the cache was still filling, after a planned 120 s peak of only 3.05 req/s, and seed 1004's burst run failed its baseline check; both stay in n = 5. The seed-12 run at 2.2 was still cold after 1800 s at λ = 1. In the replication the cold burst runs preempted running requests 151 to 182 times per run, against none in their controls.

\subsection{B.3 Planned surges}

At λ = 2.2 with no burst, a pre-specified test found that four of five schedules whose planned 120 s rate reached 3.4 req/s went cold by themselves and stayed cold (share staying warm ≤ 0.657, one-sided 95 \% bound). None of the 14 counted schedules that stayed below 3.4 on the test's 5 s grid did (one has an exact peak of 3.400): 0 of 9 with peaks of 3.125 to 3.400 (share going cold ≤ 0.28) and 0 of 5 below 3.125 (≤ 0.451). A fifteenth, seed 914 (peak 3.392), went cold 223 s after its planned rate first reached 3.1 req/s, 11 s past the test's limit; it is not counted, and counting it would not change the outcome. The seeds were picked from their planned arrivals alone, before any run. The test followed an observation, that every earlier departure without a burst had come after a planned surge of 3.24 to 3.49 req/s, and it does not separate the peak from the slower rise of planned load around it; the rate actually sent does not order the outcome (our long version, Appendix B.4).

\subsection{B.4 Idle time, re-warming, caching off and the cache wipe}

\textbf{Think gap.} Under the cap of 40, follow-up turns reused 0.25--0.28 of their prefix after think gaps under 1 s and 0.000--0.003 after gaps of 5 to 25 s, in 3 of 3 seeds (lower bound 0.368; fixed before the analysis). The replication's controls reused nearly everything at every gap, so they show that the measurement works, not that long gaps cause misses; the check does not itself measure how long an idle prefix survives.

\textbf{Re-warming.} The pre-specified rival reading held that reuse would return once the sessions in service fell to what the pool holds, 24.4 to 31.5. They fell through that range within about three minutes of the drain, and reuse came back at the drain, with 6.7 to 16.2 sessions in service. The two readings predict nearly the same time here, so these runs do not separate them.

\textbf{Caching off.} With caching off at λ = 0.80, about the same share of the open-loop cache-off keep-up capacity (1.0 req/s) as λ = 2.0 is of the closed-loop warm capacity of 2.4, the server queue emptied 338 to 390 s after the burst in 2 of 2 counted seeds (lower bound 0.224); the third was not counted, because both its runs completed 0.945 of the planned requests before the burst, under the 0.95 required. This does not show that the cache is necessary for the cold state: the load is 0.44 of the all-miss capacity, against 1.11 at the cold cell.

\textbf{Cache wipe.} In one run at λ = 2.0, calls to the server's prefix-cache reset endpoint, each also restarting every running request, replaced the burst for 300 s. The engine went cold beside a recovered control, but the run shows re-prefill work, not cache loss alone.

A server-side bound on the running batch, \texttt{-\/-max-\allowbreak{}num-\allowbreak{}seqs}, could not separate the working set from pool pressure at this cell: 16 already limits the warm engine, and 23, the next bound that does not, lets the pool fill to 0.975.

\subsection{B.5 Session caps}

\textbf{Caps} are held at the load generator, on the number of sessions in service; burst requests pass them. The cap at each seed's control peak never binds on the healthy schedule. The pausing cap of 22 (Table 8) was engaged inside the cold state, to test a cap as a rescue: while more than 22 sessions hold a slot, a session gives up its slot between turns, and gets the next free slot first.

\begin{table*}[tp]
\leftskip=0pt\rightskip=0pt\parfillskip=0pt plus 1fil\relax
\textbf{Table 11.} The session-cap cells: closed-loop turns at λ = 2.0, \texttt{-\/-max-\allowbreak{}num-\allowbreak{}batched-\allowbreak{}tokens} 2048; the test counted, k of n, bounds and the time the test was fixed as in Table 5; the last column applies the turn-release criterion of Table 4 to every run after the fact, as cold / recovered / neither, with the controls it finds warm (``none'': the setting had no control of its own). In the last row the count is the pre-specified one; the total before the drain, which adds the seeds whose reuse returned later, and its bound were read afterwards.
\par\smallskip
\noindent\begin{tabular}{@{}
  >{\raggedright\arraybackslash}p{(\linewidth - 12\tabcolsep) * \real{0.2174}}
  >{\raggedright\arraybackslash}p{(\linewidth - 12\tabcolsep) * \real{0.0783}}
  >{\raggedright\arraybackslash}p{(\linewidth - 12\tabcolsep) * \real{0.1652}}
  >{\raggedright\arraybackslash}p{(\linewidth - 12\tabcolsep) * \real{0.1739}}
  >{\raggedright\arraybackslash}p{(\linewidth - 12\tabcolsep) * \real{0.1130}}
  >{\raggedright\arraybackslash}p{(\linewidth - 12\tabcolsep) * \real{0.0696}}
  >{\raggedright\arraybackslash}p{(\linewidth - 12\tabcolsep) * \real{0.1826}}@{}}
\toprule\noalign{}
\begin{minipage}[b]{\linewidth}\raggedright
Cell
\end{minipage} & \begin{minipage}[b]{\linewidth}\raggedright
Seeds
\end{minipage} & \begin{minipage}[b]{\linewidth}\raggedright
Counted
\end{minipage} & \begin{minipage}[b]{\linewidth}\raggedright
k of n
\end{minipage} & \begin{minipage}[b]{\linewidth}\raggedright
Bounds
\end{minipage} & \begin{minipage}[b]{\linewidth}\raggedright
Fixed
\end{minipage} & \begin{minipage}[b]{\linewidth}\raggedright
Turn-release criterion, every run
\end{minipage} \\
\midrule\noalign{}
Session cap at each seed's control peak (25--29) & 15--19 & cold & 0 of 5 & ≤ 0.451 & R & post hoc: 0 / 5 / 0; none \\
Session cap of 40 & 15--17 & cold & 2 of 3 & 0.135--0.983 & R & post hoc: 3 / 0 / 0; none \\
Pausing cap of 22, engaged at 1980 s inside the cold state & 15, 17, 19 & reuse returned to the admitted sessions within 240 s of the cap holding (pre-specified outcome: mixed) & 1 of 3 (post hoc, before the drain: 3 of 3) & 0.017--0.865 (post hoc: ≥ 0.368) & R & not computed \\
\bottomrule\noalign{}
\end{tabular}
\end{table*}

Under the cap of 40 the third seed was labelled re-warming by the cap's own test (its follow-up hit rate had climbed from 0.08 to 0.15, against 1.0 at baseline) but stayed backlogged (our long version, Appendix B.5). The caps engaged from the start are compared with the replication's uncapped runs, made days earlier on the earlier kernel, and a cap computed from the pool was not run; the pausing cap's uncapped runs ran beside it and stayed cold.

\subsection{B.6 How load generators release turns}

Table 12 gives the release rule of eleven load generators and modes, from nine projects (§5.3).

\begin{table*}[tp]
\leftskip=0pt\rightskip=0pt\parfillskip=0pt plus 1fil\relax
\textbf{Table 12.} How LLM load generators release a session's next turn, read from each tool's source on 25 November 2026, at the default-branch commit given, or from its paper where no code was found. Closed, open and held as in §3.2. ``Read from code'' marks a rule the tool's documentation does not state.
\par\smallskip
\noindent\begin{tabular}{@{}
  >{\raggedright\arraybackslash}p{(\linewidth - 8\tabcolsep) * \real{0.1905}}
  >{\raggedright\arraybackslash}p{(\linewidth - 8\tabcolsep) * \real{0.1071}}
  >{\raggedright\arraybackslash}p{(\linewidth - 8\tabcolsep) * \real{0.1190}}
  >{\raggedright\arraybackslash}p{(\linewidth - 8\tabcolsep) * \real{0.2976}}
  >{\raggedright\arraybackslash}p{(\linewidth - 8\tabcolsep) * \real{0.2857}}@{}}
\toprule\noalign{}
\begin{minipage}[b]{\linewidth}\raggedright
Tool
\end{minipage} & \begin{minipage}[b]{\linewidth}\raggedright
Read at
\end{minipage} & \begin{minipage}[b]{\linewidth}\raggedright
Sessions
\end{minipage} & \begin{minipage}[b]{\linewidth}\raggedright
Next turn, by default
\end{minipage} & \begin{minipage}[b]{\linewidth}\raggedright
Other modes
\end{minipage} \\
\midrule\noalign{}
vLLM, \texttt{vllm\ bench\ serve} & a588d39 & no: first turn only & --- (requests open: all at once, or Poisson or gamma at a set rate) & trace replay at recorded times: open \\
vLLM, multi-turn benchmark & a588d39 & yes & closed; an optional random gap after the reply & --- \\
SGLang, serving benchmark & 1a6164a & some datasets & closed, no think time & Mooncake rounds: open, every round at the session's time \\
SGLang, HiCache multi-turn benchmark & 1a6164a & yes & closed, then sent by a shared Poisson dispatcher & a barrier between rounds \\
NVIDIA AIPerf & d3ffc40 & yes & synthetic sessions: closed; timestamped trace replay: held & per-user rate: held; Baseten traces: closed, or open in strict mode \\
NVIDIA GenAI-Perf & 5ec2b20 & yes & closed, a delay after the reply & --- \\
GuideLLM & 20abd43 & yes & no default; user and replay profiles: closed & replay by timestamp: held \\
LLMPerf & f1d6bed & no & --- (requests closed: one in flight per worker) & --- \\
inference-perf & 083ff6d & optional & single-turn, open by default; conversation replay: closed & shared-prefix sessions at a set rate: held (read from code) \\
LLMRunner (Upadhyaya and Mishra 2026) & paper & yes & closed, a think time after the reply & --- \\
AgentReplay (Pan et al.~2026, §3.2) & paper & yes & closed, after the required earlier requests & --- \\
\bottomrule\noalign{}
\end{tabular}
\end{table*}

\FloatBarrier
\section{Appendix C. The metastability conditions and the turnover time}

\subsection{C.1 The six conditions}

We pre-specified six conditions for calling the state at a load a metastable failure. At λ = 2.0 all held except the order clause of condition 4. We therefore call the state metastable by Bronson et al.'s definition (§5.1), not by our full pre-specified rule. The six conditions and their results:

\begin{enumerate}
\def\labelenumi{\arabic{enumi}.}
\tightlist
\item
  the trigger has ended and λ is unchanged. \emph{Met by design} (§3.3);
\item
  the control runs at that load are recovered. \emph{Met:} 5 of 5 in the replication, 5 of 5 in the long window (§4.2, Table 5);
\item
  most seeds at that load count: a cold burst run beside a recovered control (§3.4). \emph{Met:} 5 of 5 (§4.2);
\item
  the cold state is memory-limited. Levels: mean KV usage at least 0.80, and a mean running batch at least twice its baseline mean but always below the 256-request limit. \emph{Met} at the end of the window in every cold run analysed. Order: the loop's signals change in the hypothesised order (reuse lost, then prompts recomputed, then a large batch, then a full pool). \emph{Not met:} 0 of 1 judged (seed 43; below);
\item
  the cold state persists through the 4500 s observation window of a long-window run. \emph{Met:} 4 of 4, and 1 of 1 on seed 43 (§4.2);
\item
  after the drop empties the backlog and λ is restored, the engine recovers. \emph{Met:} 4 of 4, and 1 of 1 on seed 43 (§4.2, Figure 2).
\end{enumerate}

\textbf{The links and their order.} All four links of the loop (reuse lost, prompts recomputed, a large batch, a full pool) were present in every 300 s span of the cold runs analysed: 5 of 5 in the replication (lower bound 0.549), 4 of 4 in the earlier matrix (0.473) and 5 of 5 at λ = 2.4, and in no span tested of the same-seed controls at λ = 2.0. The order clause, fixed before its runs, failed for two reasons. The order fails mechanically on a burst, whose own requests raise the running batch before reuse falls, or in the same 10 s step (15 of 16 runs); read afterwards, the planned order held in 0 of 16 cold burst runs. The clause also limited preemptions to 0.01 of completed requests, and that limit failed as a finding: the cold state preempted 0.028 and 0.031 of completed requests on seed 43's long-window run and on the wipe run, which failed the clause on preemptions alone.

\subsection{C.2 The token work and the turnover time}

\textbf{Token work.} The cold engine's rate of uncached prompt tokens, over the same rate in the open-loop cache-off sweep, had a median of 1.028 (1.023 to 1.029) in the replication's five runs, within the tolerance of 0.05; over the closed-loop sweep it was 1.012 to 1.018 (post hoc). That tolerance was fixed before the ratio was computed but on runs already reported, so the reading is retrospective. We also checked fifteen numeric ranges against models fitted to this setup, fourteen pre-specified and one post hoc: eleven held, all describing the cold engine, and the four that missed describe the warm side and how fast the engine leaves a disturbance. They check consistency, not whether a model transfers (our long version, Appendix C.3).

\textbf{The turnover time (post hoc).} The engine allocated about 5,300 tokens per second in the cold state, 1.75 completions per second at a mean served prompt of 3,030 tokens. Counting the 128 output tokens too, the free pool turns over in 0.87 s rather than 0.9 s (0.05 × 96,656 / (1.75 × 3158)).

\FloatBarrier
\section{Appendix D. The concurrent preprints}

\textbf{Load ratios (our arithmetic; more in our long version, Appendix D).} Lu et al.~(2026, §3) report no all-miss capacity, so ours is a rough estimate: before the surge their engine uses 2.5K of 31K tokens/s at a hit rate of 0.95; with every turn missing it would need about 50K tokens/s (2.5K / 0.05), about 1.6 times the 31K. Valse and Jannesari (2026) state theirs, and their burst tests start at a nominal 1.35 times it. Their successor report tests 200-session bursts at a nominal 1.25 and 1.15 times. Without a cap, every such run lost its hits (Table 1, note e), but not all met its stricter rule for a trap: at 1.25, 2 of 4 did (its Table 11); at 1.15, 4 of 4 on an A100 and 2 of 8 on an A40 (its Table 18). Trapped engines also stayed cold after every cut to 1.15 (its §3.2). Huang and Liu (2026, §4) ran their synthetic workload at 0.035 and 0.04 sessions/s, about 2.7 to 3.1 times the 0.013 sessions/s (1/S) that their cost fit on cache-off runs gives.

\textbf{Dai et al.~(2026)} overload vLLM 0.31.0 for 15 minutes, then watch it for 30 more at a lower rate chosen as sustainable. On their synthetic workload (contexts from a median of 4,096 tokens up to 32 thousand), the engine ended cold in 8 of 10 overload runs and in none of 3 runs without the overload (their §2.2). Over all five settings, 22 of 23 paired overload runs ended cold and one recovered on its own (their §5.2).

\textbf{Recovery.} In Valse and Jannesari's report, all three runs cut below the all-miss capacity were still trapped 6300 s later (their §5). On SGLang their successor report places the recovery boundary near the all-miss capacity: at 0.95 of it, the number of active sessions fell in all 6 A100 runs, but hits returned within 12 h in only 1 (its §3.2). In Huang and Liu's report, gateways that park sessions recovered 5 or 7 of 7 runs (Table 1), and an admission-only cap recovered 1 of 7 on the same seeds (their Table 3).

\textbf{Burst size.} Counted as all-miss work, our burst adds about 1.3 engine-seconds per second (432 / 1.798 / 180), against about 4.2 for Huang and Liu's and 47 for Valse and Jannesari's paired tests (our long version, Appendix B.6). Valse and Jannesari's smallest burst that trapped every seed comes to about 14. These figures overstate the preprints' bursts, whose later turns can hit the cache.

\end{document}